\documentclass[a4paper,fleqn,10pt]{cas-sc}
\usepackage{setspace}
\RenewDocumentCommand{\printorcid}{}{}
\ExplSyntaxOn
\cs_set:Npn \__first_footerline: { \group_begin: \small\sffamily \__short_authors: \group_end: }
\ExplSyntaxOff
\usepackage[numbers,square,sort&compress]{natbib}
\usepackage[nopatch=footnote]{microtype}
\hypersetup{pdfauthor={Kaiyuan Hou, Jiahao Zhong, Hongdan Zheng, Hang Qi, Pei Yin},pdftitle={HistGroup: Decomposing Ranking Gains in Temporal Knowledge Graph Forecasting}}
\shorttitle{HistGroup: Decomposing Ranking Gains}
\shortauthors{K. Hou et al.}
\makeatletter
\g@addto@macro\UrlBreaks{\do a\do b\do c\do d\do e\do f\do g\do h\do i\do j\do k\do l\do m\do n\do o\do p\do q\do r\do s\do t\do u\do v\do w\do x\do y\do z\do 0\do 1\do 2\do 3\do 4\do 5\do 6\do 7\do 8\do 9}
\makeatother
\makeatletter
\AddToHook{enddocument/afterlastpage}{\immediate\write\@auxout{\string\csxdef{lastpage}{\the\ReadonlyShipoutCounter}}}
\makeatother
\begin{document}

\title[mode=title]{HistGroup: Decomposing Ranking Gains\texorpdfstring{\\}{ }in Temporal Knowledge Graph Forecasting}

\author[1]{Kaiyuan Hou}
\ead{houkaiyuan1234567@gmail.com}

\author[1]{Jiahao Zhong}
\ead{2610235@tongji.edu.cn}

\author[2]{Hongdan Zheng}
\ead{2211321@tongji.edu.cn}

\author[2]{Hang Qi}
\ead{qihang7750@outlook.com}

\author[3]{Pei Yin}
\cormark[1]
\ead{pyin@usst.edu.cn}

\affiliation[1]{
    organization={Shanghai Research Institute for
    Intelligent Autonomous Systems, Tongji University},
    city={Shanghai},
    postcode={201210},
    country={China}
}

\affiliation[2]{
    organization={School of Mathematical Sciences, and Key Laboratory of Intelligent Computing and Application (Ministry of Education), Tongji University},
    city={Shanghai},
    postcode={200092},
    country={China}
}

\affiliation[3]{
    organization={Business School, University of Shanghai for Science and Technology},
    city={Shanghai},
    postcode={200093},
    country={China}
}

\cortext[1]{Corresponding author}

\begin{abstract}
In temporal knowledge graph forecasting, even random tie
breaking can improve mean reciprocal rank (MRR) under
average-rank evaluation. Gains over historical baselines
therefore do not establish whether a forecaster can
distinguish among candidates that history leaves tied.
We introduce HistGroup, a model-agnostic framework for
evaluating within-group discrimination via conditional
score reassignment. History determines which candidates
can exchange scores, while the forecaster determines
which global ranks they can occupy. For each filtered
query, HistGroup uniformly reassigns scores among
candidates with equal historical support, such as pair or
directed triple presence or count, preserving each group's
potentially nonconsecutive global ranks. Averaging global
reciprocal ranks across the answer's group yields its
expected reciprocal rank in $O(n\log n)$ time per query,
handling ties without retraining or Monte Carlo sampling.
This expectation decomposes MRR gain into the assignment
gap (observed minus expected MRR) and the gain retained
under reassignment. Residual fusion, adding two predictors'
weighted score difference to pair memory, outperforms pair
memory on ICEWS14, ICEWS18 and YAGO despite negative
assignment gaps under pair presence. Switching to directed
triple presence reverses the gap in every ICEWS fit
without changing predictions. Among queries with peers
under all four references, familiar partners lacking the
queried triple account for 95.3\% and 93.7\% of this shift
on ICEWS14 and ICEWS18. At fixed component scores and
weight, removing subtraction improves MRR and filtered
Hits@1 in every ICEWS14 and YAGO fit, with within-group
assignment providing over 99.5\% of the MRR gain.
\end{abstract}

\ExplSyntaxOn
\box_gset_wd:Nn \g_stm_key_box { 0pt }
\ExplSyntaxOff
\maketitle
\hypersetup{pdfauthor={Kaiyuan Hou, Jiahao Zhong, Hongdan Zheng, Hang Qi, Pei Yin},pdfsubject={Temporal knowledge graph forecasting and ranking evaluation}}
\section{Introduction}

Temporal knowledge graphs (TKGs) represent interactions between
entities as time-stamped facts, enabling the prediction of future
events from historical observations~\cite{wang2017kge,guan2023event}.
The recurrence of past interactions makes historical memory a
natural baseline for TKG forecasting~\cite{poursafaei2022better,
gastinger2024tgb2}. A simple memory rule can distinguish recent
partners from previously unseen candidates while assigning identical
scores to members of each group. How effectively a forecaster
distinguishes these candidates is central to understanding its
improvement over historical memory.

Consider an official who has previously interacted with two
countries. Which country will the official visit next? Suppose
both countries tie for first under a historical baseline. Under
average-rank scoring, the correct destination receives a reciprocal
rank of $2/3$. Breaking the tie by a fair coin toss raises its
expected reciprocal rank to $(1+1/2)/2=3/4$, without any information
about the forthcoming visit. A higher mean reciprocal rank (MRR)
can therefore arise even when a predictor cannot distinguish
historically equivalent candidates. It remains unclear
how much of the observed gain reflects the model's ability
to identify the correct answer among these candidates.

Existing approaches to ranking evaluation address related questions.
McSherry and Najork~\cite{mcsherry2008ties} average over rankings
compatible with ties in predicted scores, whose treatment can
substantially affect knowledge graph evaluation~\cite{sun2020reevaluation}.
Hoyt et al.~\cite{hoyt2022rank} compare observed ranks with a
uniform random reference given the candidate count. However,
candidates tied by history may receive distinct model scores and
occupy nonconsecutive positions in the global ranking. Evaluating
their ordering requires a reference that accounts for both their
historical equivalence and the ranking positions available to them.

We introduce HistGroup to quantify how much of an MRR gain
comes from ranking correct answers ahead of their historical
peers. For each query, uniform reassignment of saved scores
among candidates with equal historical support preserves
the global ranks available to each group. HistGroup uses these
ranks to compute the expected MRR exactly, without enumerating
permutations. We call the difference
between observed and expected MRR the \emph{assignment gap}.
On YAGO, pair memory achieves an MRR of 0.607. Residual fusion
raises MRR to 0.646, yet uniform reassignment of its scores
within the same memory groups yields an expected MRR of 0.658.
The resulting negative gap offsets part of the gain. Augmented
additive fusion also beats pair memory and achieves a positive
gap on the same queries.

The choice of historical reference also matters. In link
prediction~\cite{liben2007link}, a familiar partner may appear in
a new role. Consider Abdullah Abdullah's visit to the North Atlantic
Treaty Organization (NATO) in ICEWS14. NATO ranks ninth among
7,128 candidates. Its reciprocal rank falls below the mean for
the official's 16 recent partners but exceeds the mean for
candidates with no recorded visit in the historical window.
Changing the comparison group reverses the sign of the assignment
gap while NATO's rank remains unchanged.

We examine this dependence on historical reference across ICEWS14,
ICEWS18 and YAGO, and investigate the effect of peer coverage on
GDELT. Drawing on studies of topical continuity in scientific
careers~\cite{shi2015fabric,foster2015innovation}, we further
examine whether coauthored publications help distinguish research
topics tied by first-author histories.

We make three contributions.
\begin{enumerate}[(1)]

\item \textbf{An exact decomposition of ranking gains.}
We derive the expected MRR under uniform score reassignment
within historical groups. Using global ranks and accounting
for ties, HistGroup separates the assignment gap from the
gain retained under reassignment in $O(n\log n)$ time per
query, without retraining or Monte Carlo sampling.
We show that even the answer's global rank and the ordering
of its historical peers together can leave the sign of the
assignment gap undetermined.

\item \textbf{A sign reversal under fixed rankings.}
We show that switching from pair presence to directed triple
presence turns the assignment gap from negative to positive
in all five fits on each ICEWS benchmark, with residual
rankings and queries held fixed. Among queries with peers
under all four references, familiar partners without the
queried triple in the historical window account for 95.3\%
of the shift on ICEWS14 and 93.7\% on ICEWS18.

\item \textbf{The cost of score subtraction.}
We isolate the effect of subtracting one predictor's score
from another by replaying the same component scores at a
fixed fusion weight of 0.25. Removing subtraction improves
MRR and filtered Hits@1 in every fit on ICEWS14 and YAGO.
HistGroup attributes 99.98\% and 99.54\% of the respective
MRR gains to improved score assignment within groups
defined by pair presence.

\end{enumerate}


\section{Related work}

\subsection{Ranking evaluation and randomization}

The interpretation of an observed rank depends on which
alternative ranks are available to the correct answer.
McSherry and Najork~\cite{mcsherry2008ties} derive evaluation
measures by averaging over permutations within tied score
groups while preserving the ordering between groups.
Saha et al.~\cite{saha2022ties} extend tie-aware evaluation
through ta-Hit@$k$, which distributes available top-$k$
positions fractionally among candidates tied at the cutoff.
Under the average-rank convention used here, two candidates
tied for first both miss Hits@1 (rank $1.5$), whereas five
tied for first all qualify for Hits@3 (rank $3$).
In knowledge graph completion, Sun et al.~\cite{sun2020reevaluation}
show that tie-handling conventions can affect comparisons
between models. Hoyt et al.~\cite{hoyt2022rank} account for
chance performance across different candidate-set sizes,
while Rossi et al.~\cite{rossi2021comparative} demonstrate
that aggregate metrics can obscure performance differences
across structurally distinct groups of facts.

Historical ties introduce a distinct evaluation problem.
Candidates receiving identical scores under a historical
baseline may occupy different and even nonconsecutive
positions in a model's final ranking. Conventional random
tie breaking preserves the rank positions occupied by each
baseline tie group, whereas within-group score reassignment
preserves the global rank positions allocated to each
historical group by the fitted model. This distinction
allows the contribution of within-group score assignment
to be assessed while retaining the model's global ranking
structure. Table~\ref{kbs:reference-comparison}
summarizes the differences among these evaluation references.

\begin{table}[pos=!htbp]
\centering
\begingroup\singlespacing
\renewcommand{\arraystretch}{1.16}
\setlength{\belowcaptionskip}{5pt}
\hyphenpenalty=10000\relax
\exhyphenpenalty=10000\relax
\caption{Evaluation references differ in what they hold fixed. Groups defined by history can differ from those formed by ties in predicted scores.}
\label{kbs:reference-comparison}
\begin{tabular}{@{}>{\raggedright\arraybackslash}p{.285\linewidth}@{\hspace{.03\linewidth}}>{\raggedright\arraybackslash}p{.31\linewidth}@{\hspace{.03\linewidth}}>{\raggedright\arraybackslash}p{.345\linewidth}@{}}
\toprule
\textbf{Reference} & \textbf{Held fixed} & \textbf{Averaged or reassigned} \\
\midrule
Tie-compatible rankings~\mbox{\cite{mcsherry2008ties,saha2022ties}} & Groups of tied scores and the order between those groups & Average over all orders within each group of tied scores. \\
\addlinespace[4pt]
Uniform random rank~\cite{hoyt2022rank} & Candidate count for each query & Average over all possible answer ranks with equal weight. \\
\addlinespace[4pt]
Conditional assignment audit (this study) & Historical groups and each group's multiset of final scores & Average over score reassignments within each historical group, retaining global average ranks for ties. \\
\bottomrule
\end{tabular}
\endgroup
\end{table}

The choice of what to preserve under randomization also
arises in other areas of machine learning and network
analysis. Conditional permutation importance evaluates a
feature by shuffling its values within strata defined by
other variables~\cite{debeer2020conditional}. Randomized
reference models for temporal networks preserve selected
properties of the event stream~\cite{gauvin2022randomized}.
For example, shuffling contact timestamps preserves the
interaction topology while altering temporal paths available
for spreading~\cite{karsai2011burst}.

Recent studies have also examined how historical information
affects temporal link prediction evaluation. Huang et
al.~\cite{huang2026strikingness} use temporal rules to
estimate event strikingness and incorporate it into weighted
ranking metrics. Fei et al.~\cite{fei2026proximity}
investigate how historical structural proximity distinguishes
correct destinations from competing candidates.
HistGroup keeps the event stream and query weights fixed
and constructs a conditional reference distribution by
reassigning final model scores among candidates with equal
historical support. This enables an exact assessment of
within-group score assignment, even when the fitted model
produces no ties and historical peers occupy nonconsecutive
positions in the global ranking.

\subsection{Historical information in temporal knowledge graphs}

Temporal knowledge graph models differ in how they represent
and exploit historical interactions.
Know-Evolve~\cite{trivedi2017evolve} models event occurrence
in continuous time, while RE-Net~\cite{jin2020recurrent}
predicts future events autoregressively.
TeMP~\cite{wu2020temp} employs temporal message passing for
knowledge graph completion.
RE-GCN~\cite{li2021regcn} updates entity and relation
representations across successive graph snapshots, and
Hu et al.~\cite{hu2024rgtga} incorporate relation graphs
with time-guided attention. Other approaches retrieve
query-specific evidence through explanatory
subgraphs~\cite{han2021xerte}, temporal path
search~\cite{sun2021traveler}, logical
rules~\cite{liu2022tlogic} or inductive path
representations~\cite{tipnn2024}.

Several models explicitly account for recurring interactions.
CyGNet~\cite{zhu2021cygnet} combines copying from historical
records with generation over the full entity vocabulary.
TiRGN~\cite{li2022tirgn} integrates local temporal dynamics
with global recurrence patterns.
CENET~\cite{xu2023cenet} employs contrastive learning to
capture historical and non-historical dependencies, while
GTRL~\cite{tang2024gtrl} incorporates entity-group structure
into temporal representations. A model that favours familiar
entities can achieve high ranks for recent partners even
when it struggles to distinguish among them. This motivates
evaluating the allocation of scores within groups defined
by historical support.

Structured knowledge can further guide representation
learning through logical
rules~\cite{yang2017neurallp,guo2016kale,guo2018ruge}
and ontological
constraints~\cite{chen2021owl,kulmanov2022deepgo}.
In our experiments, an event taxonomy introduces a soft
constraint on relation embeddings during training, while
historical interactions independently define the candidate
groups used for evaluation.

Despite differences in how these models encode and exploit
historical information, their predictions can be evaluated
under a common historical reference. HistGroup provides a
model-agnostic framework for assessing within-group
discrimination directly from saved candidate scores,
without modifying the underlying architecture or retraining
the predictor. This allows forecasting models with different
mechanisms for exploiting history to be compared under
consistent historical criteria.

\subsection{Recurrence and novelty in link prediction}

The definition of a new interaction influences both
benchmark construction and model evaluation.
ConceptDrift~\cite{shariatmadari2025conceptdrift} investigates
emerging links between biomedical concepts across temporal
snapshots. TGB-Seq~\cite{yi2025tgbseq} reduces the prevalence
of repeated edges to emphasize novel interactions, while
CRAFT~\cite{yi2025craft} uses recent interaction histories
to predict both previously observed and unseen destinations.

In a multi-relational graph, a familiar partner may participate
in a relation that has never been observed between the two
entities within the historical window. Under pair presence,
such a candidate shares a group with other recent partners.
Under directed triple presence, its group also includes
candidates with no recent contact. These alternative definitions
of recurrence can lead to different assessments of the same
prediction.

HistGroup separates the historical reference used for
evaluation from the scoring rule used for prediction.
By holding model scores and test queries fixed, we examine
how changes in historical group membership affect the
assignment gap. This allows us to assess whether a predictor's
apparent advantage in identifying familiar partners extends
to distinguishing among them in a given relational context.


\section{Conditional assignment audit}

\begin{figure}[pos=!htbp]\centering
\includegraphics[width=\linewidth]{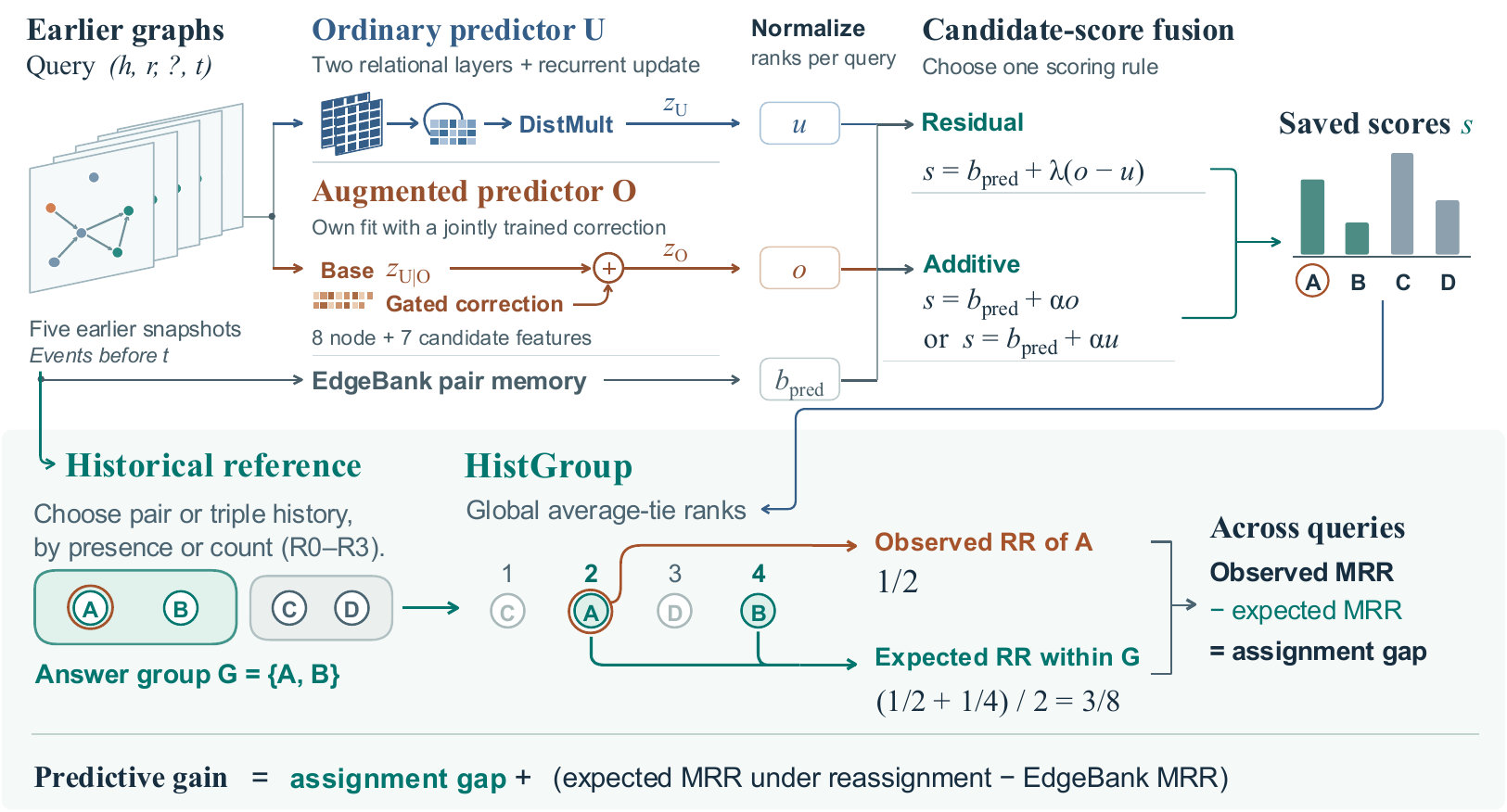}
\singlespacing
\caption{HistGroup evaluates fused scores by reassigning them
within groups defined by interaction history. The question mark
denotes the tail entity to be predicted. In the example, A and B
rank second and fourth. Under uniform reassignment, A's expected
reciprocal rank is $3/8$. Its observed reciprocal rank is $1/2$,
giving a query-level assignment gap of $1/8$.}
\label{v06:overview}
\end{figure}

HistGroup quantifies how much of a forecaster's gain in mean
reciprocal rank (MRR) comes from assigning scores to individual
candidates within historical groups. The prediction baseline
$b_{\mathrm{pred}}$ determines the gain to be explained. The
historical reference $b_{\mathrm{ref}}$ determines which candidates
can exchange scores. The two can coincide or encode different
notions of recurrence. Fig.~\ref{v06:overview} illustrates the
audit using the ordinary and augmented predictors described in
Section~\ref{kbs:predictors}. For each filtered query, HistGroup
ranks the recorded answer using the saved scores and identifies
the global ranks available to that answer under reassignment
(\hyperref[sup:four]{Supplementary Fig.~\ref*{sup:four}}).

\subsection{Historical groups and exact reassignment}

Consider a filtered query with $n$ candidates, a recorded
answer indexed by $+$ and final scores $s=(s_1,\ldots,s_n)$.
Higher scores indicate better predictions. The historical
reference assigns the answer to the group
\begin{equation}
    G=\{i:b_{\mathrm{ref},i}=b_{\mathrm{ref},+}\},
\qquad m=|G|.
\end{equation}
We rank all filtered candidates in descending order of
their scores and assign tied candidates the average of
the positions they occupy. The resulting global rank
of a candidate with score $v$ is
\begin{equation}
r_s(v)=\#\{j:s_j>v\}
       +\frac{\#\{j:s_j=v\}+1}{2}.
\label{kbs:rank}
\end{equation}

We uniformly permute the final scores within each historical
group. Every permutation preserves the full multiset of scores,
so the global rank attached to each score value stays fixed.
Only scores in $G$ can reach the answer. Each member of $G$
is equally likely to supply its score, so a value occurring
$j$ times in $G$ reaches the answer with probability $j/m$.
For any function $g$ of the answer's rank, the exact conditional
expectation is therefore
\begin{equation}
\mu_g(b_{\mathrm{ref}},s)
=\frac{1}{m}\sum_{i\in G}g\bigl(r_s(s_i)\bigr).
\label{kbs:expectation}
\end{equation}
We use $g(r)=1/r$ for reciprocal rank (RR) and
$g(r)=\mathbf{1}\{r\leq k\}$ for Hits@$k$.
For RR, the query-level assignment gap is
$1/r_s(s_+)-\mu_{\mathrm{RR}}(b_{\mathrm{ref}},s)$.
Each term in Eq.~\eqref{kbs:expectation} uses the rank in
the full filtered list, including any intervening positions
occupied by candidates from other groups.

Consider four candidates A, B, C and D with historical scores
$(1,1,0,0)$ and A as the correct answer. Two predictors assign
the same four distinct scores to these candidates and both
rank A second. If B ranks first, the expected RR of A is
$(1/2+1)/2=3/4$, giving a gap of $-1/4$. If B ranks fourth,
as in Fig.~\ref{v06:overview}, the expectation falls to
$(1/2+1/4)/2=3/8$ and the gap rises to $1/8$. Moving the
historical peer from first to fourth reverses the sign of
the gap even though A retains the same global rank.
With three or more group members, their relative order can
also stay fixed while the gap changes sign, as in the
ICEWS14 example in Section~\ref{kbs:gain-results}.

HistGroup computes Eq.~\eqref{kbs:expectation} with one global
sort and a scan of the filtered list. The calculation takes
$O(n\log n)$ time and $O(n)$ space per query without retraining
or Monte Carlo sampling. Any strictly increasing transformation
of the final scores preserves the expectation. When all
candidates form one group and all scores are distinct, the
answer rank is uniform over $\{1,\ldots,n\}$.

\subsection{Decomposing ranking gains}

Across $N$ filtered queries, let $M=\operatorname{MRR}(s)$
denote the observed MRR, $B=\operatorname{MRR}(b_{\mathrm{pred}})$
the baseline MRR and $\bar\mu$ the mean of the query-specific
expectations in Eq.~\eqref{kbs:expectation} for RR. We define
the predictive gain and the assignment gap as
\begin{align}
\Delta_{\mathrm{pred}} &= M-B,\\
\Delta_{\mathrm{assign}} &= M-\bar\mu.
\label{kbs:gaps}
\end{align}

To measure how well the forecaster uses the ranks available
to each historical group, HistGroup fixes the scores allocated
to the group, including their multiplicities and global ranks,
and randomizes which member receives each score.
Comparing $M$ with $\bar\mu$ isolates the contribution of
the observed assignment. Comparing $\bar\mu$ with $B$ measures
the gain that survives reassignment. Together these comparisons
give the exact decomposition
\begin{equation}
    \Delta_{\mathrm{pred}}
=\underbrace{(M-\bar\mu)}_{\text{assignment gap}}
+\underbrace{(\bar\mu-B)\rlap{.}}_{\text{gain under reassignment}}
\end{equation}

A positive assignment gap means that correct answers receive
higher reciprocal ranks on average than uniform reassignment
would give them. A negative gap means that reassignment would
improve MRR. A forecaster with a negative gap still beats
the baseline exactly when the retained gain $\bar\mu-B$
exceeds the magnitude of the assignment deficit.
Under uniform reassignment, the expected gap is zero by
construction. A formal permutation test additionally requires
exchangeability under the null hypothesis for the proposed
permutations~\cite{winkler2014perm,hemerik2018exact}.

When $b_{\mathrm{ref}}=b_{\mathrm{pred}}$, we can further
isolate the gain from breaking baseline ties at random.
Suppose the answer's baseline tie spans positions $a$ through
$b$. Its reciprocal average rank is $2/(a+b)$. Breaking the
tie uniformly at random gives an expected RR of
$(b-a+1)^{-1}\sum_{j=a}^{b}1/j$~\cite{mcsherry2008ties}.
By strict convexity of $1/r$, this exceeds $2/(a+b)$ whenever
$b>a$. Let $T$ be the mean of these tie-breaking expectations
over queries. Then
\begin{equation}
\Delta_{\mathrm{pred}}
=\Delta_{\mathrm{assign}}+(\bar\mu-T)+(T-B).
\label{kbs:three-term}
\end{equation}
The term $T-B$ measures the gain from randomly resolving
baseline ties while preserving the positions of the baseline
groups. The term $\bar\mu-T$ measures the change in expected
RR when each group occupies the ranks assigned by the fitted
model. It reflects both movement across groups and any ties
remaining in the final scores. If the model preserves the
order of the baseline groups and fully resolves all ties,
then $\bar\mu=T$.

\subsection{Reference sensitivity and peer coverage}

Holding predictions, queries and the prediction baseline fixed
keeps $M$, $B$ and total predictive gain unchanged. Changing
the historical reference can still redistribute that gain
between the two components. For references $R$ and $R'$,
the change in the assignment gap is exactly
\begin{equation}
    \Delta_{\mathrm{assign}}(R')-\Delta_{\mathrm{assign}}(R)
=\bar\mu(R)-\bar\mu(R').
\end{equation}
The gap changes sign if and only if the two expectations lie
on opposite sides of $M$. For example, a familiar partner's RR
may fall below the mean for recent partners yet exceed the mean
for candidates with no recorded interaction of the queried type.

The reference also determines whether the answer has any peers.
If $m=1$, or if all members of $G$ receive identical final
scores, reassignment leaves the answer's rank unchanged.
Let $C$ denote the fraction of queries with $m>1$ and
$\Delta_{m>1}$ the mean assignment gap on those queries.
Since singleton groups contribute zero, for a fixed fit and
reference with $C>0$ we have
\begin{equation}
\Delta_{\mathrm{assign}}=C\,\Delta_{m>1}.
\end{equation}
If $C=0$, the overall gap is zero and the conditional mean is
undefined. We report coverage alongside the gap and restrict
matched comparisons to queries with peers under every reference
being compared.

The global ranks available to a group also bound the attainable
gap. Let $r_{\min}=\min_{i\in G}r_s(s_i)$. The largest possible
query-level gap is $1/r_{\min}-\mu_{\mathrm{RR}}$.
If at least $k$ candidates strictly outrank every member of
$G$, then $r_{\min}\geq k+1$. A miss at Hits@$k$ alone does
not imply this bound, since a tie can span the cutoff.

\subsection{Comparing scoring rules at a fixed reference}

To quantify the contribution of a scoring decision at
inference, we apply two scoring rules to the same saved
component scores while holding the historical reference,
filtered candidate sets and recorded answers fixed.
Let $Y_q(z)$ denote the RR of the recorded answer for
query $q$ under scoring rule $z\in\{0,1\}$. The mean
paired difference in MRR is
\begin{equation}
\tau = \frac{1}{N}\sum_{q=1}^{N}
\bigl[Y_q(1)-Y_q(0)\bigr]
= \bigl[\Delta_{\mathrm{assign}}(1)
-\Delta_{\mathrm{assign}}(0)\bigr]
+ (\bar{\mu}_1-\bar{\mu}_0).
\label{kbs:paired-effect}
\end{equation}
Both outcomes are directly computable for every query
by replaying the saved scores. This comparison isolates
the change in ranking performance attributable to switching
the scoring rule for the fitted predictors. The two terms
provide an exact algebraic decomposition of this change
into differences in within-group assignment and expected
MRR under reassignment. They do not identify independent
causal pathways. Establishing how individual components
of the trained predictors produce these scores is a
separate question of mechanistic
interpretability~\cite{geiger2025causal}.

For an additive correction $s_i=b_i+\lambda d_i$ with
$\lambda\geq0$, suppose the baseline has at least two
distinct score levels. Let $\Delta_B$ denote the smallest
positive difference between these levels and
$W_d=\max_i d_i-\min_i d_i$ the range of corrections.
Since $s_i-s_j\geq\Delta_B-\lambda W_d$ for any $b_i>b_j$,
the condition $\Delta_B>\lambda W_d$ guarantees strict
order preservation across baseline groups. We can also
check the final scores directly. The order is strictly
preserved if and only if the minimum final score in each
higher group exceeds the maximum final score in the
adjacent lower group.

Under strict order preservation, splitting a tie worsens
at least one member's rank. If both rules preserve this order
and resolve every tie, and $b_{\mathrm{ref}}=b_{\mathrm{pred}}$,
then $\bar{\mu}_1=\bar{\mu}_0=T$. The entire MRR change
then equals the change in the assignment gap by
Eq.~\eqref{kbs:paired-effect}. Section~\ref{kbs:controls}
applies these checks to subtraction, and
\hyperref[sup:order]{Supplementary Section~\ref*{sup:order}}
provides the derivation.


\section{Experimental set-up}

\subsection{Datasets}

We evaluate HistGroup on three temporal knowledge graph
forecasting benchmarks using their standard chronological
splits~\cite{gastinger2024baselines}. ICEWS14 and ICEWS18
record daily political events from two periods of the same
archive~\cite{boschee2015icews}. YAGO represents
YAGO3 facts~\cite{mahdisoltani2015yago3} as annual
snapshots~\cite{jin2020recurrent}. Table~\ref{kbs:datasets}
summarizes the three datasets.

\begin{table}[pos=!htbp]\centering\small\singlespacing
\caption{Benchmark statistics. Relation and split counts exclude
inverse edges. Each test fact yields one tail query and one
inverse query for head prediction.}
\label{kbs:datasets}
\setlength{\tabcolsep}{3pt}
\begin{tabular*}{\linewidth}{@{\extracolsep{\fill}}lrrcrrrr@{}}
\toprule
Dataset & Entities & Relations & Step & Train & Validation & Test & Test queries\\
\midrule
ICEWS14 & 7,128  & 230 & Day  & 74,845  & 8,514  & 7,371  & 14,742\\
ICEWS18 & 23,033 & 256 & Day  & 373,018 & 45,995 & 49,545 & 99,090\\
YAGO    & 10,623 & 10  & Year & 161,540 & 19,523 & 20,026 & 40,052\\
\bottomrule
\end{tabular*}
\end{table}

For a query $(h,r,?,t)$, we rank the fixed entity vocabulary
using only events observed before $t$, including earlier test
events. The test periods span 31 days on ICEWS14, 34 days on
ICEWS18 and six annual steps on YAGO. We filter out other
known answers to the same query at $t$~\cite{bordes2013transe}.
Sampling candidates can distort model comparisons in
recommendation~\cite{krichene2020sampled} and link
prediction~\cite{li2023pitfalls}. It can also remove historical
peers and change their ranks. We therefore retain the full
filtered list~\cite{huang2023tgb} for each answer.

We also evaluate an ICEWS14-trained predictor on GDELT
without refitting it. In a separate author--topic ranking
task, we use prior first-author papers to define groups
and papers across all byline positions to score topics
(Section~\ref{kbs:gdelt}).

\subsection{Baselines}
\label{kbs:predictors}

Our primary baseline is a windowed EdgeBank pair
memory~\cite{poursafaei2022better}. It assigns a score of one
to candidates that interacted with $h$ in either direction
during the window and zero to all others. We set the window
to 15\% of the training and validation span, giving 51 days
on ICEWS14, 41 days on ICEWS18 and 28 time steps on YAGO.
Two further memory baselines score candidates by the presence
or count of the directed triple $(h,r,c)$ in the same window.

We evaluate adapted CyGNet~\cite{zhu2021cygnet} on all three
benchmarks and adapted RE-GCN~\cite{li2021regcn} and
TLogic~\cite{liu2022tlogic} on both ICEWS benchmarks. CyGNet
uses separate forward and inverse models with copy weights
of 0.5 on ICEWS14 and YAGO and 0.8 on ICEWS18. For RE-GCN,
we link actors to their name prefixes and parenthetical
qualifiers, using a third relation for full names without
qualifiers. This static graph uses actor labels with unknown
availability dates. We select RE-GCN checkpoints by raw
validation MRR and evaluate all models on the same filtered
lists. We fit TLogic once per ICEWS period.

For the fusion experiments, we combine pair memory with two
neural predictors. The ordinary predictor $U$ encodes the
five preceding snapshots with a two-layer relational
graph convolutional network (R-GCN)~\cite{schlichtkrull2018rgcn}
and a gated recurrent unit~\cite{cho2014gru}, followed by a
DistMult decoder~\cite{yang2015distmult}. The augmented predictor
$O$ learns its own base logit $z_{U\mid O,i}$ and two auxiliary
scores $e_{+,i}$ and $e_{-,i}$ for candidate $i$. Three gates
control the correction using compatibility, temporal and
support evidence from prior events. For gate $k$, let $a_{ki}$
be its logit and $m_{ki}$ its binary availability mask. With
$\sigma$ denoting the logistic function, the augmented logit is
\begin{equation}
\begin{aligned}
\gamma_i &= \prod_{k\in\{\mathrm{sem},\mathrm{time},\mathrm{sup}\}}
                 m_{ki}\,\sigma(a_{ki}),\\
z_{O,i} &= z_{U\mid O,i}
 + c_0\gamma_i\tanh\!\left(\frac{0.25e_{+,i}-0.50e_{-,i}}{c_0}\right).
\end{aligned}
\label{kbs:augmented-logit}
\end{equation}
The correction has magnitude at most $c_0\gamma_i$ and vanishes
if any required evidence is unavailable. In that case $O$
returns its own base score, which can still differ from the
score fitted independently by $U$
(\hyperref[sup:protocol]{Supplementary Section~\ref*{sup:protocol}}).

We train a data-induced variant of $O$ on all three benchmarks.
On ICEWS, we also group relations by their two-digit CAMEO
codes~\cite{cameo2012manual} and compare this grouping with
frequency-matched and permuted groups under the same
architecture. We specified these controls after the initial
ICEWS test evaluations.

We put the three components on a common scale before fusion.
For a raw score vector $x$ over the $n$ filtered candidates,
let $r_x(x_i)$ be the descending midrank in Eq.~\eqref{kbs:rank}.
The normalized score is the ascending midrank divided by $n$,
\begin{equation}
\widetilde{x}_i
=\frac{n+1-r_x(x_i)}{n}
=\frac{2\#\{j:x_j<x_i\}+\#\{j:x_j=x_i\}+1}{2n}.
\label{kbs:component-midrank}
\end{equation}
Thus tied candidates receive equal scores and a unique
top-ranked candidate receives one. We denote the normalized
scores of pair memory, $U$ and $O$ by $b_{\mathrm{pred}}$,
$u$ and $o$, respectively. Additive fusion uses
$b_{\mathrm{pred}}+\alpha u$ or $b_{\mathrm{pred}}+\alpha o$.
Residual fusion uses $b_{\mathrm{pred}}+\lambda(o-u)$ to
reward candidates that rank higher under $O$ than under $U$.
Subtraction can also cancel shared support. If both predictors
rank a candidate uniquely first, then $o=u=1$ and its residual
is zero.

Under pair presence (R0), we first compare the rules at their
validation-selected weights (Section~\ref{kbs:gain-results}).
Since these weights can differ, we isolate subtraction in a
second comparison. We apply Eq.~\eqref{kbs:paired-effect} to
the same saved components at a common weight of $0.25$,
\[
s^{(0)}=b_{\mathrm{pred}}+0.25(o-u),\qquad
s^{(1)}=b_{\mathrm{pred}}+0.25o .
\]
The main paired comparison uses CAMEO augmentation on ICEWS14
and data-induced augmentation on YAGO (Section~\ref{kbs:controls}).
We also compare $s^{(1)}$ with $b_{\mathrm{pred}}+0.25u$ to
evaluate the two predictors under addition. Since $U$ and
$O$ fit separate base paths, their score difference cannot
isolate the training effect of the gated correction.

We choose $0.25$ to preserve the order of the two R0 groups.
For a recent partner $i$ and a window-absent candidate $j$,
Eq.~\eqref{kbs:component-midrank} gives
$b_{\mathrm{pred},i}-b_{\mathrm{pred},j}=\Delta_B=1/2$
regardless of group size. Write $s=b_{\mathrm{pred}}+d/4$,
where $d\in\{o-u,o,u\}$. The range $W_d=\max_k d_k-\min_k d_k$
is at most $2(1-1/n)$ for the residual and $1-1/n$ for either additive
correction. Hence all three rules satisfy
\begin{equation}
s_i-s_j
\geq \Delta_B-\frac{W_d}{4}
\geq \frac12-\frac12\left(1-\frac1n\right)
=\frac{1}{2n}>0 .
\label{kbs:fixed-weight-margin}
\end{equation}
Consequently, only rivals in the answer's R0 group $G$ can
change its rank. For a fixed query $q$, let $r_z$ be the
answer's global midrank under rule $z$ and
$v_{iz}=s_i^{(z)}-s_+^{(z)}$ the score margin of rival $i$.
Write $\psi(v)=\mathbf{1}\{v>0\}+\tfrac12\mathbf{1}\{v=0\}$.
Subtracting the two midranks in Eq.~\eqref{kbs:rank} gives
\begin{equation}
Y_q(1)-Y_q(0)
=\frac{r_0-r_1}{r_0r_1}
=\frac{1}{r_0r_1}\sum_{i\in G\setminus\{+\}}
  \bigl[\psi(v_{i0})-\psi(v_{i1})\bigr].
\label{kbs:rival-contribution}
\end{equation}
Overtaking a strictly higher-scoring rival reduces the answer's
rank by one position. Breaking a tie in the answer's favour
reduces it by half a position. The factor $1/(r_0r_1)$ gives
each such change more weight near the top of the list.

\subsection{Metrics}
\label{kbs:visit-context}\label{kbs:visit-peers}

We compute MRR and Hits@$k$ ($k=1,3,10$) from global midranks
on the filtered list. Hits@1 requires the recorded answer
to rank uniquely first. For each query, we average the
reciprocal ranks of the candidates in the answer's historical
group, including the answer itself. The mean of these values
over queries gives the expected MRR $\bar{\mu}$ under uniform
reassignment. Given observed MRR $M$ and pair-memory MRR $B$,
we decompose the predictive gain $M-B$ into the assignment
gap $M-\bar{\mu}$ and the gain retained under reassignment
$\bar{\mu}-B$.

For query $q=(h,r,?,t)$, let $N_T(c)$ count occurrences of
$(h,r,c)$ in the reference window before $t$. Each observed
triple $(s,r,o)$ is augmented with its inverse $(o,r^{-1},s)$,
where $r^{-1}$ is treated as a distinct relation.
Let $N_P(c)$ count occurrences of $(h,r',c)$
over all relations $r'$, pooling both interaction directions.
We group candidates that have equal values of the selected
reference score,
\begin{equation}
\begin{aligned}
b_{\mathrm{ref}}^{(0)}(c)&=\mathbf{1}\{N_P(c)>0\},&
b_{\mathrm{ref}}^{(1)}(c)&=\mathbf{1}\{N_T(c)>0\},\\
b_{\mathrm{ref}}^{(2)}(c)&=N_P(c),&
b_{\mathrm{ref}}^{(3)}(c)&=N_T(c).
\end{aligned}
\label{kbs:reference-scores}
\end{equation}
The first row records pair and directed triple presence
(R0 and R1). The second splits each presence group by count
(R2 and R3). At the default 15\% window, R0 reproduces the
ties of pair memory.

For the fixed-weight comparison under R0, we quantify how
unresolved ties affect the gain from removing subtraction.
By Eq.~\eqref{kbs:fixed-weight-margin}, both rules allocate
the same $m$ consecutive positions to the answer's group.
Let $T_q$ be the mean of the reciprocals of these positions,
as in Eq.~\eqref{kbs:three-term}. Rule $z$ partitions them
into equal-score blocks $\mathcal{I}_q(z)$, including
singletons. A block $I$ assigns its mean position $\bar k_I$
to every member. Since $\sum_{k\in I}(k-\bar k_I)=0$,
the shortfall of the reassignment expectation $\mu_q(z)$
from $T_q$ is
\begin{equation}
\begin{aligned}
\ell_q(z)
&=T_q-\mu_q(z)
=\frac{1}{m}\sum_{I\in\mathcal{I}_q(z)}
    \left(\sum_{k\in I}\frac{1}{k}-\frac{|I|}{\bar k_I}\right)\\
&=\frac{1}{m}\sum_{I\in\mathcal{I}_q(z)}
    \sum_{k\in I}\frac{(k-\bar k_I)^2}{k\,\bar k_I^2}
\geq 0 .
\end{aligned}
\label{kbs:tie-shortfall}
\end{equation}
Singletons contribute zero. For example, a tie at positions
1 and 2 contributes $1/(6m)$, whereas the same two-way tie
at positions 2 and 3 contributes only $1/(30m)$.

The common $T_q$ cancels when we compare the two rules.
For a nonzero MRR change $\tau$, Eq.~\eqref{kbs:paired-effect}
therefore gives the share attributable to the change in
the assignment gap,
\begin{equation}
\frac{\Delta_{\mathrm{assign}}(1)-\Delta_{\mathrm{assign}}(0)}{\tau}
=1-\frac{1}{N\tau}\sum_{q=1}^{N}
  \bigl[\ell_q(0)-\ell_q(1)\bigr].
\label{kbs:assignment-share}
\end{equation}
The share equals one whenever the two rules have equal mean
shortfalls, even if both leave some ties unresolved. It can
exceed one if the change in expected MRR opposes the observed
change. For the shares in Section~\ref{kbs:controls}, we
average the changes in the assignment gap and MRR across
fits before taking their ratio. All reported shares are
calculated from unrounded values.

To assess reference sensitivity, we now hold predictions,
fusion weights and filtered lists fixed and vary the reference
(Section~\ref{kbs:reference-results}).
On the full ICEWS test streams, we fix CAMEO residual rankings
and compare R0 windows covering 5\%, 15\% and 30\% of the
training and validation span with the full prior history.
To compare R0--R3, we fix the data-induced residual rankings
and the 15\% window on each benchmark.

Let $G_q^{(j)}$ be the answer's group under R$j$. We report
the gap and peer coverage, the fraction of queries with
$|G_q^{(j)}|>1$, on the full test stream. For matched
comparisons we use $Q^*=\{q:\min_{0\leq j\leq 3}|G_q^{(j)}|>1\}$.
We classify an answer $c$ as pair absent if $N_P(c)=0$,
pair only if $N_P(c)>0$ and $N_T(c)=0$, and triple seen
if $N_T(c)>0$. These states refer to the window alone.
We check for earlier interactions among absent pairs and
verify the reconstructed R0 and R1 group sizes against the
archived sizes for every query and seed.

When we switch from R0 to R1, the candidates in
$A_q=G_q^{(1)}\setminus G_q^{(0)}$ enter the answer's group
and those in $D_q=G_q^{(0)}\setminus G_q^{(1)}$ leave it.
Let $\rho_{qi}$ denote candidate $i$'s global reciprocal rank
and $\mu_q^{(j)}$ the mean reciprocal rank in $G_q^{(j)}$.
The query-level gap is $d_q^{(j)}=\rho_{q+}-\mu_q^{(j)}$.
With the ranking fixed, the answer's reciprocal rank cancels.
Centering each candidate's contribution on the R0 mean gives
\begin{equation}
d_q^{(1)}-d_q^{(0)}
=\frac{
  \displaystyle\sum_{i\in A_q}(\mu_q^{(0)}-\rho_{qi})
  +\displaystyle\sum_{i\in D_q}(\rho_{qi}-\mu_q^{(0)})
}{|G_q^{(1)}|}.
\label{kbs:membership-change}
\end{equation}
For a candidate whose reciprocal rank lies below the R0 mean,
entry contributes positively to the change in the gap and
departure contributes negatively.

\begin{figure}[pos=!htbp]\centering
\includegraphics[width=\linewidth]{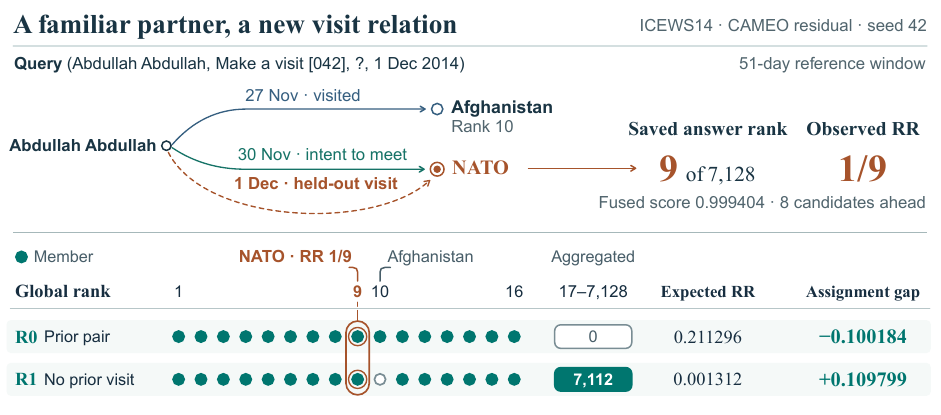}
\singlespacing
\caption{Pair presence (R0) and directed visit presence (R1)
for a fixed ICEWS14 ranking (CAMEO residual, seed 42). We
selected the earliest forward visit query on the first test
day whose answer was a recent partner with at least one R0
peer. Filled markers denote group members. The open marker
at rank 10 denotes the only recent partner excluded under R1.}
\label{v06:structured_fusion}
\end{figure}

Figure~\ref{v06:structured_fusion} illustrates the R0--R1
comparison for a pair-only answer. On 1 December 2014,
ICEWS14 records a visit by Abdullah Abdullah to NATO. He had
expressed an intent to meet or negotiate with NATO on
30 November, but the preceding 51 days contain no recorded
visit to NATO. Its fused score of 0.999404 places it ninth
among 7,128 candidates. Under R0, the 16 recent partners
occupy ranks 1--16 and have a mean reciprocal rank of 0.211296.

Under R1, NATO joins all candidates with no recorded visit
by Abdullah in the window. Only Afghanistan (rank 10) leaves
the group because Abdullah had visited it on 27 November
(\hyperref[sup:query]{Supplementary Fig.~\ref*{sup:query}g}).
In Eq.~\eqref{kbs:membership-change}, Afghanistan contributes
a negative term because $1/10<0.211296$. Removing it alone
would raise the mean for the 15 remaining members to 0.218715.
The 7,112 entrants average only 0.000853, bringing the mean
for all 7,127 members down to 0.001312. NATO's reciprocal
rank stays at $1/9$, so the gap changes from $-0.100184$
to $+0.109799$.

We average over queries within each neural fit and report
the mean and sample standard deviation across five fits.
For paired ICEWS comparisons, let $D_{fq}$ denote the metric
difference for fit $f$ and query $q$, and let $Q_t$ contain
the queries on date $t$. In each of 10,000 bootstrap replicates,
we independently draw five seeds and as many dates as in the
test period, both with replacement. If $a_f$ and $b_t$ count
the draws of fit $f$ and date $t$, the replicate estimate is
\begin{equation}
\widehat{\tau}^{\,*}
=\frac{\displaystyle\sum_{f=1}^{5}a_f\sum_t b_t
             \sum_{q\in Q_t}D_{fq}}
       {\displaystyle 5\sum_t b_t\,|Q_t|}.
\label{kbs:paired-bootstrap}
\end{equation}
All queries on a given date share its multiplicity. The
denominator preserves equal weight per sampled query even
when dates differ in size. The 2.5th and 97.5th percentiles
give pointwise 95\% intervals. We check sensitivity to temporal
dependence using circular blocks of three and seven
dates~\cite{kunsch1989block}. We archive all 92 contrasts
across five comparison families.

In the calibration experiment (Section~\ref{kbs:simulation-results}),
the answer probabilities are known. For baseline score $b_i$
and latent signal $z_i$, we set
$p_i=\exp(1.2b_i+\beta z_i)/\sum_j\exp(1.2b_j+\beta z_j)$.
Let $\mathcal{G}$ partition the candidates of one simulated
query into reference groups, and let $\bar\rho_G$ be the
mean global reciprocal rank in $G$. Averaging over all
possible answers gives the oracle gap
\begin{equation}
\begin{aligned}
\Gamma_q(\beta)
&=\sum_{G\in\mathcal{G}}\sum_{i\in G}
     p_i(\rho_{qi}-\bar\rho_G)\\
&=\sum_{G\in\mathcal{G}}\frac{1}{|G|}
    \sum_{\substack{i,j\in G\\i<j}}
    (p_i-p_j)(\rho_{qi}-\rho_{qj}).
\end{aligned}
\label{kbs:oracle-pairs}
\end{equation}
A pair contributes positively when the more probable answer
ranks higher. At $\beta=0$, all members of a baseline group
have equal probabilities, so every pair contributes zero.

\subsection{Implementation details}

For $U$ and $O$, we use 64-dimensional hidden states, eight
basis matrices per R-GCN layer and dropout of 0.1. We optimize
both models with AdamW~\cite{loshchilov2019adamw} at a learning
rate of $3\times10^{-4}$, weight decay of $10^{-5}$ and batch
size of 512 for up to 200 epochs. We stop after 15 consecutive
epochs without improvement in validation MRR. Both models
are implemented in PyTorch and trained on CPUs.

The auxiliary encoder in $O$ has 16 hidden units. We set
$c_0=0.5$ in Eq.~\eqref{kbs:augmented-logit}. All variants
of $O$ use a common loss $L_{\mathrm{common}}$ comprising
binary cross-entropy and penalties for semantic misalignment,
ranking inversions under insufficient support and gate activity,
with respective penalty weights 0.01, 0.001 and 0.001.

For the three grouped ICEWS variants, let $\mathcal{R}$ be
the set of forward
relation types and $K\subseteq\mathcal{R}$ the types with
a group assignment $c(r)$. Write $w_r^{(\delta)}$ for the
$d$-dimensional embedding of relation $r$ in direction
$\delta$ (forward or inverse) and $\bar w_{c(r)}^{(\delta)}$
for its group centroid in that direction. We add the following
penalties to the common training loss,
\begin{equation}
\begin{aligned}
L_H &= \frac{1}{2|K|d}\sum_{\delta=0}^{1}\sum_{r\in K}
    \left\|w_r^{(\delta)}-\bar w_{c(r)}^{(\delta)}\right\|_2^2,\\
L_I &= \frac{1}{|\mathcal{R}|d}\sum_{r\in\mathcal{R}}
    \left\|w_r^{(0)}-w_r^{(1)}\right\|_2^2,\\
L_{\mathrm{grouped}} &= L_{\mathrm{common}}+0.01L_H+0.01L_I .
\end{aligned}
\label{kbs:grouped-objective}
\end{equation}
Only mapped relations enter $L_H$, whereas $L_I$ pairs every
forward relation with its inverse. The data-induced variant
uses $L_{\mathrm{common}}$ alone
(\hyperref[sup:protocol]{Supplementary Section~\ref*{sup:protocol}}).
For example, CAMEO draws the embedding of relation 042
(\emph{Make a visit}) towards the mean of seven mapped
relations in group 04.
\hyperref[sup:query]{Supplementary Fig.~\ref*{sup:query}}
shows how the group mean and the relation-specific deviation
contribute to NATO's DistMult base score.

We use seeds 42--46 for all neural models. For each positive
training triple, we replace the tail to sample one negative,
excluding triples observed at or before the target timestamp.
Within each dataset and seed, $U$ and the variants of $O$
start from identical base parameters and update them
independently. They use the same negatives and minibatch
order in every epoch they complete in common.

For $U$ and $O$, we select checkpoints and fusion weights
on two successive validation panels of 256 queries each.
The panels cover days 304--318 and 319--333 on ICEWS14,
days 240--254 and
255--269 on ICEWS18, and timestamps 178--179 and 180--182
on YAGO. For each ICEWS setting, we select the smallest
weight in $\{0,0.25,0.5,0.75,1\}$ maximizing validation MRR
at seed 42 and freeze it across the five fits before testing
on days 334--364 on ICEWS14 and 270--303 on ICEWS18. On YAGO, we
select weights per seed before testing at timestamps 183--188.

We use float64 for fusion and float32 for reciprocal ranks.
To check for numerical tie breaks, we repeat the fixed-weight
comparison using the integer numerators in
Eq.~\eqref{kbs:component-midrank}
(\hyperref[sup:audit]{Supplementary Section~\ref*{sup:audit}}).
Counting candidates strictly above and tied with each answer
independently reproduces the YAGO pair-memory MRR of 0.606950.


\section{Results}

\subsection{Predictive gain and assignment gap}
\label{kbs:gain-results}

\begin{figure}[pos=!t]\centering
\includegraphics[width=\linewidth]{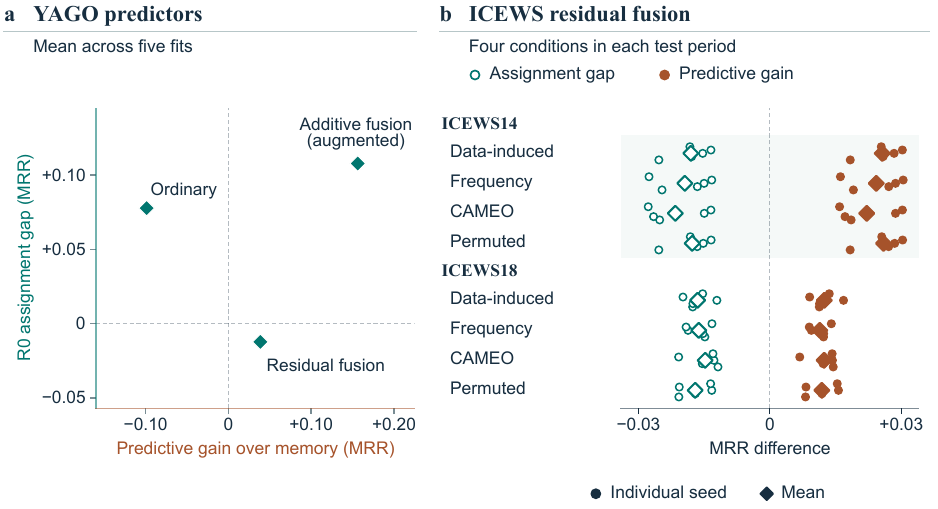}
\singlespacing
\caption{Predictive gain over pair memory and R0 assignment
gap on the full test streams with the 15\% window.
(a) Diamonds show five-fit means on YAGO.
(b) Filled and open circles show predictive gains and
assignment gaps, respectively, for individual ICEWS fits.
Diamonds mark the corresponding means.}
\label{kbs:residual}
\end{figure}

On YAGO, residual fusion and augmented additive fusion both
improved on pair memory. Only augmented addition exceeded
its expected MRR under uniform reassignment within R0 groups
(Fig.~\ref{kbs:residual}a and
Table~\ref{kbs:models}). The rules differed by
0.002568 in expected MRR under reassignment and by 0.117491
in observed MRR.

Residual fusion raises MRR from 0.606950 to 0.645763.
Reassigning its scores among historical peers would raise
MRR further to 0.658013 on average. The assignment gap of
$-0.012250$ therefore offsets part of the gain of $0.051063$
retained under reassignment, leaving a predictive gain of
$0.038813$. With augmented additive fusion, observed MRR
reaches 0.763254 against an expectation of 0.655445.
The assignment gap of $+0.107809$ and the gain of $+0.048495$
retained under reassignment sum to a total gain of $+0.156304$.

The residual gap was negative in all five fits
($-0.015213$ to $-0.006784$), and the augmented additive gap
was positive in all five ($+0.102166$ to $+0.111286$).
Adding the ordinary predictor alone also yielded a positive
gap of $+0.105812$ (MRR 0.760850,
\hyperref[sup:yago]{Supplementary Table~\ref*{sup:yago}}).
Development tuning selected weights of 0.25 or 0.50
for residual fusion and 0.75 or 1.00 for augmented addition.
These comparisons therefore reflect both the scoring rule
and its weight.

\begin{table}[pos=!htbp]
\centering\singlespacing
\setlength{\belowcaptionskip}{5pt}
\caption{Panel A gives complete-stream MRR, gain over pair memory and R0 assignment gap (differences are rounded after subtraction). Pair-memory MRR is 0.1000 on ICEWS14, 0.0469 on ICEWS18 and 0.6069 on YAGO. Where five fits are available, we report mean MRR and its sample standard deviation across fits; TLogic has one fit per ICEWS dataset, and native YAGO fits for RE-GCN and TLogic were unavailable. Table~\protect\ref{kbs:native} includes the deterministic recurrence controls. Panel B gives MRR for average-tie pair memory ($B$), uniform baseline tie breaking ($T$), within-R0 reassignment of residual scores ($\bar\mu$), and the fitted data-induced residual.}
\label{kbs:models}
{\fontsize{10}{14}\selectfont
\setlength{\tabcolsep}{4pt}
\begin{tabular*}{\linewidth}{@{\extracolsep{\fill}}llrrrr@{}}\toprule
A. Dataset & Predictor & Fits & MRR & $\Delta_{\rm pred}$ & $\Delta_{\rm assign}$ \\\midrule
ICEWS14 & Ordinary & 5 & $0.0953\,\pm\,0.0047$ & $-0.0047$ & $+0.0736$ \\
 & Ordinary additive & 5 & $0.2846\,\pm\,0.0020$ & $+0.1847$ & $+0.1409$ \\
 & Data-induced residual & 5 & $0.1256\,\pm\,0.0045$ & $+0.0257$ & $-0.0180$ \\
 & Data-induced additive & 5 & $0.2888\,\pm\,0.0047$ & $+0.1889$ & $+0.1451$ \\
 & Adapted CyGNet & 5 & $0.3889\,\pm\,0.0007$ & $+0.2889$ & $+0.2968$ \\
 & Adapted RE-GCN & 5 & $0.4249\,\pm\,0.0017$ & $+0.3249$ & $+0.3337$ \\
 & TLogic & 1 & $0.4260$ & $+0.3260$ & $+0.3140$ \\
\midrule
ICEWS18 & Ordinary & 5 & $0.1071\,\pm\,0.0065$ & $+0.0602$ & $+0.0893$ \\
 & Ordinary additive & 5 & $0.1980\,\pm\,0.0040$ & $+0.1511$ & $+0.1240$ \\
 & Data-induced residual & 5 & $0.0593\,\pm\,0.0029$ & $+0.0124$ & $-0.0165$ \\
 & Data-induced additive & 5 & $0.2003\,\pm\,0.0028$ & $+0.1534$ & $+0.1264$ \\
 & Adapted CyGNet & 5 & $0.2761\,\pm\,0.0002$ & $+0.2292$ & $+0.2309$ \\
 & Adapted RE-GCN & 5 & $0.3264\,\pm\,0.0007$ & $+0.2795$ & $+0.2797$ \\
 & TLogic & 1 & $0.2945$ & $+0.2476$ & $+0.2387$ \\
\midrule
YAGO & Ordinary & 5 & $0.5082\,\pm\,0.0199$ & $-0.0988$ & $+0.0778$ \\
 & Ordinary additive & 5 & $0.7609\,\pm\,0.0026$ & $+0.1539$ & $+0.1058$ \\
 & Data-induced residual & 5 & $0.6458\,\pm\,0.0022$ & $+0.0388$ & $-0.0122$ \\
 & Data-induced additive & 5 & $0.7633\,\pm\,0.0036$ & $+0.1563$ & $+0.1078$ \\
 & Adapted CyGNet & 5 & $0.7280\,\pm\,0.0004$ & $+0.1211$ & $+0.0814$ \\
\bottomrule
\end{tabular*}}
\par\medskip
{\small\begin{tabular}{lrrrr}\toprule
B. Dataset & Memory $B$ & Uniform $T$ & Reassigned $\bar\mu$ & Residual\\\midrule
ICEWS14 & 0.09998 & 0.14371 & 0.14367 & 0.12565\\
ICEWS18 & 0.04688 & 0.07582 & 0.07579 & 0.05932\\
YAGO & 0.60695 & 0.65971 & 0.65801 & 0.64576\\
\bottomrule\end{tabular}}
\end{table}

On both ICEWS benchmarks, all four residual variants improved
on pair memory but had negative mean R0 gaps
(Fig.~\ref{kbs:residual}b). For CAMEO residual
fusion, the MRR gains were $+0.022126$ on ICEWS14
(95\% interval $[0.016811,0.027886]$) and $+0.012402$ on
ICEWS18 ($[0.009524,0.014456]$). The corresponding gaps were
$-0.021563$ and $-0.014750$. After weighting by query share,
answers in the higher of two distinct memory groups accounted
for 99.80\% and 99.49\% of the respective full-stream deficits.

Data-induced additive fusion and adapted CyGNet exceeded
both pair memory and their R0 reassignment expectations on
all three benchmarks. Adapted RE-GCN and TLogic did so on
both ICEWS streams (Table~\ref{kbs:models} and
\hyperref[sup:ice14]{Supplementary Tables~\ref*{sup:ice14}} and
\hyperref[sup:ice18]{\ref*{sup:ice18}}).

The ordinary predictor shows that a positive assignment gap
can also accompany a loss relative to memory.
On YAGO, its MRR of 0.508191 falls below pair memory and
uniform baseline tie breaking ($T=0.65971$), yet exceeds the
expectation for reassignment of its own scores
($\bar\mu=0.43040$). Its R0 assignment gap is therefore
$+0.077790$. As Eq.~\eqref{kbs:three-term} shows, the two
comparisons depend on where the predictor places each
group's scores and which ties remain. For the ordinary
predictor, $M-T$ and $M-\bar\mu$ had opposite signs in all
five fits on both YAGO and ICEWS14. The signs agreed in the
other 17 settings in Panel~A of Table~\ref{kbs:models}
(\hyperref[sup:comparison]{Supplementary Table~\ref*{sup:comparison}}).
Panel~B shows that data-induced residual fusion fell below
$T$ on all three benchmarks.

Even the order of the historical peers can remain unchanged
when the assignment gap changes sign. In a retrospectively
selected ICEWS14 query, the recorded answer and two other
candidates had each interacted five times with the head in
the preceding 51 days. These three candidates tied at
positions 5--7 under pair count (R2). Two data-induced
residual fits ranked them in the same order at global
positions $(11,12,17)$ and $(6,12,16)$, respectively.
The answer ranked twelfth overall and second within the group
in both fits. Uniform tie breaking at positions 5--7 gave an
expected RR of 0.16984 in both. Averaging over the fitted
positions instead gave 0.07769 and 0.10417. The observed
RR of $1/12$ therefore yielded gaps of $+0.00564$ and
$-0.02083$.

We checked how often this occurred when both the global
and within-group answer ranks agreed. Under R2, the gap
changed sign in 46 of 2,268 such comparisons on ICEWS14,
299 of 9,412 on ICEWS18 and 47 of 4,180 on YAGO for
data-induced residual fusion. We screened all ten pairs
of fits per query with peers and retained those matching on
both ranks. A query can contribute more than once. The matched comparisons establish that
the two ranks alone do not determine the gap
(\hyperref[sup:rankmatch]{Supplementary Table~\ref*{sup:rankmatch}}).

\subsection{Effect of score subtraction}
\label{kbs:controls}

At a common weight of 0.25, removing subtraction improved
MRR and filtered Hits@1 in every fit on ICEWS14 and YAGO
(Table~\ref{kbs:joint-loss}, Panel~A).
Switching from $b_{\mathrm{pred}}+0.25(o-u)$ to
$b_{\mathrm{pred}}+0.25o$ raised mean MRR by $0.167469$
on ICEWS14 with CAMEO augmentation (95\% interval
$[0.1582,0.1765]$) and by $0.117354$ on YAGO with
data-induced augmentation. Hits@1 rose from 4.88\% to
18.90\% on ICEWS14 and from 52.56\% to 68.11\% on YAGO.
Across the four ICEWS14 augmentations, the gain ranged
from 0.1628 to 0.1675
(\hyperref[sup:ice14]{Supplementary Table~\ref*{sup:ice14}} and
\hyperref[sup:performance]{Supplementary Section~\ref*{sup:performance}}). Under addition, replacing
$u$ with $o$ raised MRR by just 0.00494 on ICEWS14 and
0.00241 on YAGO, with gains in four of five fits on each.

At this weight, all three rules preserve the order of the
R0 groups. If both rules fully resolved ties, their
reassignment expectations would coincide. In the saved
rankings, remaining ties led to changes in $\bar\mu$ of
$+0.000039$ on ICEWS14 and $+0.000546$ on YAGO.
By Eq.~\eqref{kbs:paired-effect}, the increases in the
assignment gap ($+0.167431$ and $+0.116808$) accounted for
99.98\% and 99.54\% of the MRR gains. Order preservation
explains why these shares approach 100\%. It does not
determine the direction or magnitude of the gains.

To check for spurious tie breaks, we replayed the comparison
with integer midrank numerators. This changed 5,598 residual
answer ranks on ICEWS14 and 2,438 on YAGO.
Only two and five query--fit pairs, respectively,
changed Hits@1 status. The gains in both metrics persisted
in every fit (\hyperref[sup:audit]{Supplementary Section~\ref*{sup:audit}}).

For a YAGO query about Jill Lepore's employer (timestamp 183,
seed 42), both $U$ and $O$ ranked Harvard University first
among 10,623 candidates. Pair memory tied Harvard with the
Bancroft Prize because earlier records linked Lepore to both
through employment and an award, respectively. Harvard's
normalized scores cancelled under subtraction. The prize
rose from rank 6,590 under $U$ to 1,386 under $O$, giving
it a residual of $5{,}204/10{,}623$. Residual fusion ranked
the prize first and Harvard second. Augmented addition
placed Harvard first and the prize third.

Across the five YAGO fits, augmented addition recovered
35,088 first-place answers and lost 3,947 relative to
residual fusion. Of the recoveries, 34,131 displaced a
strictly higher-scoring rival and 957 resolved a tie.
Ordinary addition also ranked the answer first in 25,421
of the 35,088 recoveries (72.45\%). This overlap is
consistent with cancellation of shared high scores.

We also counted cases in which both $U$ and $O$ individually
beat memory in RR but residual fusion fell below it.
At the development-selected CAMEO weights, these cases
represented 23.10\% of ICEWS14 and 30.98\% of ICEWS18
query--fit pairs
(Table~\ref{kbs:joint-loss}, Panel~B).

\begin{table}[pos=!htbp]\centering\singlespacing
\setlength{\belowcaptionskip}{5pt}
\caption{Panel A reports mean MRR and filtered Hits@1 at
weight 0.25 across five fits. Panel B uses development-selected
weights. Frequency is the percentage of query--fit pairs in
which both predictors beat memory but residual fusion falls
below it. Loss share is their percentage of gross RR loss.}
\label{kbs:joint-loss}
{\fontsize{10}{14}\selectfont
\begin{tabular*}{\linewidth}{@{\extracolsep{\fill}}lrrrr@{}}
\toprule
\multicolumn{5}{@{}l}{\textbf{A. Fixed weight}\quad
ICEWS14 (CAMEO) and YAGO (data-induced)}\\
&\multicolumn{2}{c}{ICEWS14}
&\multicolumn{2}{c}{YAGO}\\
\cmidrule(lr){2-3}\cmidrule(lr){4-5}
Correction to memory & MRR & Hits@1 (\%) & MRR & Hits@1 (\%)\\
\midrule
Residual $0.25(o-u)$ & 0.12211 & 4.88 & 0.64594 & 52.56\\
Ordinary $0.25u$ & 0.28463 & 18.31 & 0.76088 & 67.71\\
Augmented $0.25o$ & 0.28958 & 18.90 & 0.76329 & 68.11\\
\midrule
\multicolumn{5}{@{}l}{\textbf{B. Development-selected weights}
\quad Joint improvements lost under subtraction}\\
&\multicolumn{2}{c}{ICEWS14 ($N=73{,}710$)}
&\multicolumn{2}{c}{ICEWS18 ($N=495{,}450$)}\\
\cmidrule(lr){2-3}\cmidrule(lr){4-5}
Augmentation & Frequency (\%) & Loss share (\%)
& Frequency (\%) & Loss share (\%)\\
\midrule
Data-induced & 20.79 & 6.42 & 31.04 & 13.35\\
Frequency-grouped & 21.67 & 7.73 & 32.69 & 10.71\\
CAMEO & 23.10 & 9.29 & 30.98 & 9.40\\
Permuted groups & 20.69 & 6.43 & 31.59 & 13.96\\
\bottomrule
\end{tabular*}}
\end{table}

To locate the source of the predictive gain, we construct
an intermediate ranking that preserves memory-group order
and sorts candidates within each group by their fused scores.
Let $R_B$, $R_L$ and $R_S$ denote the answer's reciprocal
rank under memory, the intermediate ranking and the final
ranking, respectively. The within-group change $R_L-R_B$
and the cross-group change $R_S-R_L$ sum to $R_S-R_B$.
The first term measures the change from an unresolved
baseline tie. The assignment gap instead compares the
observed RR with the mean RR available within the group.

On ICEWS14, the cross-group change was zero for all four
residual variants in every fit. The entire CAMEO gain of
$+0.022126$ came from resolving memory ties, even though
the R0 assignment gap was $-0.021563$. On ICEWS18, the
selected CAMEO weight was 0.50. The two groups' score
ranges touched, overlapped or reversed order in 44.997\%
of query--fit pairs. A within-group gain of $+0.013831$
and a cross-group change of $-0.001429$ yielded a net
gain of $+0.012402$.

On ICEWS18, the answer was the only candidate in the higher
memory group in 2,975 query--fit pairs. It ranked first
under memory, but CAMEO residual fusion reduced mean RR
to 0.885870. Reassignment left the same mean RR because
each answer had no peer. The assignment gap was therefore
zero despite the predictive loss.

For the 30,970 query--fit pairs with group sizes of two to
ten, the R0 gap was negative for Hits@1 ($-0.034027$) and
MRR ($-0.008542$), but positive for Hits@3 ($+0.017801$)
and Hits@10 ($+0.019730$). Comparing the same observed
rankings with uniform tie breaking at the original memory
positions gave differences of $-0.006792$ for Hits@3 and
$-0.026897$ for Hits@10. The signs thus depended on both
the retrieval threshold and the reference distribution.

\subsection{Sensitivity to historical references}
\label{kbs:reference-results}
\label{kbs:neighbourhood-results}

With predictions and queries fixed, a change in the assignment
gap reflects an equal and opposite change in expected MRR.
Restricting evaluation to answers with peers can also change
the query population. We examine these effects separately.

We extended the retrospective comparison in
Section~\ref{kbs:gain-results} to all four references. For
each reference $R$, we computed $T_R$ by breaking ties
uniformly at the positions assigned by $R$, keeping the
forecaster's scores fixed. Across the same 19 settings,
$M-T_R$ and $M-\bar\mu_R$ had opposite signs in 2, 5, 9
and 9 settings under R0, R1, R2 and R3, respectively.
In all 25 cases, the model fell below $T_R$ yet exceeded
its own reassignment expectation in every fit.
The 76 comparisons reuse the same 19 settings. All disagreements
involved the ordinary predictor or fusion variants. The signs agreed for CyGNet, RE-GCN and TLogic
wherever evaluated
(\hyperref[sup:refcontrast]{Supplementary Table~\ref*{sup:refcontrast}}).

We next varied the R0 window on the full ICEWS test streams.
CAMEO residual MRR stayed at 0.122110 on ICEWS14 and 0.059287
on ICEWS18. Only the 15\% window matched the predictor's
memory window. Mean gaps were negative at 15\% on all 31
ICEWS14 and 34 ICEWS18 test dates. Three-date block bootstrap
intervals were $[-0.026818,-0.015756]$ and
$[-0.017927,-0.012277]$, respectively. Seven-date blocks
gave similar bounds
(\hyperref[sup:blocks]{Supplementary Table~\ref*{sup:blocks}}).

For the 5\%, 30\% and full-history windows, gaps were
$+0.017400$, $+0.015859$ and $+0.060875$ on ICEWS14 and
$+0.005690$, $+0.004130$ and $+0.029794$ on ICEWS18.
With a 5\% audit window, some candidates classified as absent
still receive the 15\% memory bonus. With a longer window,
some candidates classified as familiar receive no bonus.
In either case, pair memory can distinguish candidates
within an audit group.

\begin{figure}[pos=!t]\centering
\includegraphics[width=\linewidth]{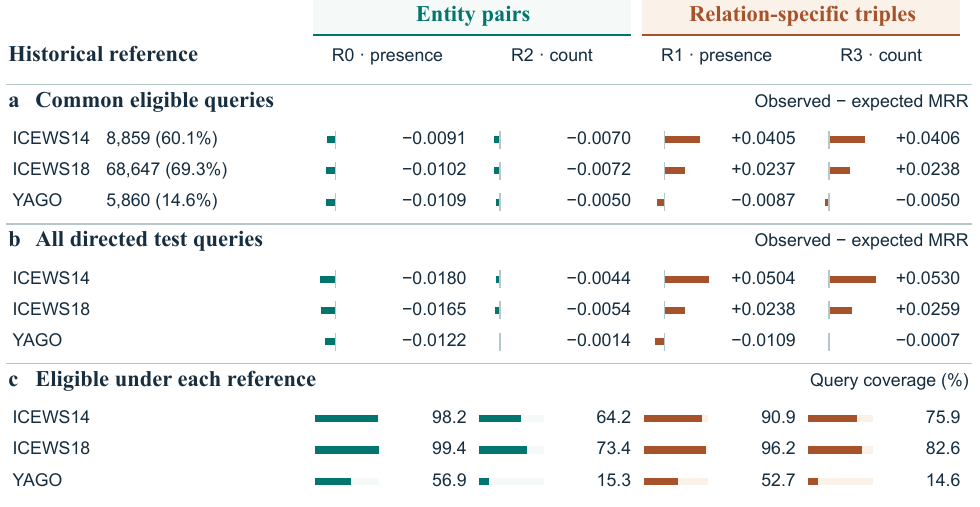}
\singlespacing
\caption{Assignment gaps and peer coverage for fixed
data-induced residual rankings, averaged across five fits.
Columns compare pair and directed triple histories by
presence and count. Mean gaps are shown for (a) queries
with an answer peer under all four references and (b) all
directed test queries. (c) Coverage gives the percentage
of queries with an answer peer under each reference.}
\label{v06:reference_sensitivity}
\end{figure}

At the default window, 8,859 ICEWS14 and 68,647 ICEWS18
queries had an answer peer under all four references.
With data-induced residual scores fixed, changing from R0
to R1 shifted the gap from $-0.009077$ to $+0.040513$ on
ICEWS14 and from $-0.010211$ to $+0.023732$ on ICEWS18
(Fig.~\ref{v06:reference_sensitivity}a).
The sign reversed in every fit on both datasets.
The same pattern held for pair counts (R2) and triple
counts (R3).

Pair memory alone yielded R1 gaps of $+0.030642$ and
$+0.018664$ on these same queries. Within the group lacking
a prior directed triple, pair memory can still rank recent
partners above candidates with no recent contact. A positive
R1 gap alone therefore provides limited evidence of
discrimination among recent partners.

On YAGO, the data-induced residual gap remained negative
under all four references in every fit on the 5,860 common
queries. The mean gap was $-0.010931$ under R0 and
$-0.008704$ under R1. Across the full streams, the median
answer-group size rose from 90 to 7,124 on ICEWS14 and from
337 to 23,027 on ICEWS18 when moving from R0 to R1.
Both YAGO medians were two
(\hyperref[sup:sizes]{Supplementary Table~\ref*{sup:sizes}}).

On YAGO, coverage fell from 56.95\% under R0 to 15.25\%
under R2 and 14.64\% under R3. Under R3, the data-induced
residual gap averaged $-0.004615$ on 5,864 eligible queries.
The 34,188 singletons contributed zero, reducing the
full-stream gap to $-0.000676$
(Fig.~\ref{v06:reference_sensitivity}b,c and
\hyperref[sup:coverage]{Supplementary Table~\ref*{sup:coverage}}).

The external models illustrate how similar MRRs can arise
from different contributions. On ICEWS14, TLogic and adapted
RE-GCN achieved MRRs of 0.42599 and 0.42487, respectively
(Table~\ref{kbs:native}). Under R0, RE-GCN's assignment gap
was 0.01966 larger, while its reassignment expectation was
0.02078 lower. RE-GCN also had the larger gap under R1--R3.
This comparison is descriptive because TLogic had one fit.
All three external models had positive gaps under all four
references on both ICEWS benchmarks.

Directed triple-count memory reached MRRs of 0.27017 on
ICEWS14, 0.20108 on ICEWS18 and 0.82358 on YAGO.
Its R3 gap is zero by construction. On YAGO, data-induced
additive fusion (0.76325) and adapted CyGNet (0.72801)
both fell below triple-count memory and its uniform
tie-breaking expectation (0.82650). Their R3 gaps had
opposite signs in every fit, averaging $+0.006405$ and
$-0.003635$, respectively. On the 5,864 queries with
R3 peers, the corresponding means were $+0.04375$ and
$-0.02483$. CyGNet's full-stream gap thus changed from
$+0.081386$ under R0 to a negative value under R3.

\begin{table}[pos=!htbp]\centering\small\singlespacing
\caption{Full-stream MRR and assignment gaps under R0--R3.
Predictions are fixed across references within each row.
An exact 0 denotes a gap that vanishes by construction.
Other entries are rounded to four decimals. Neural results
average five fits. TLogic has one fit per ICEWS period.
CyGNet and RE-GCN use the benchmark adaptations. Native
YAGO runs for RE-GCN and TLogic were unavailable.
Fig.~\ref{v06:reference_sensitivity}c reports
peer coverage.}
\label{kbs:native}
\begin{tabular}{llrrrrr}
\toprule
Dataset & Predictor & MRR & R0 & R1 & R2 & R3\\
\midrule
ICEWS14 & Pair presence & 0.1000 & 0 & $+0.0426$ & 0 & $+0.0426$\\
 & Triple presence & 0.1863 & $+0.1318$ & 0 & $+0.0268$ & 0\\
 & Triple count & 0.2702 & $+0.2097$ & $+0.0613$ & $+0.0306$ & 0\\
 & CyGNet & 0.3889 & $+0.2968$ & $+0.2183$ & $+0.0969$ & $+0.1592$\\
 & Data-induced additive & 0.2888 & $+0.1451$ & $+0.1510$ & $+0.0274$ & $+0.1080$\\
 & Data-induced residual & 0.1256 & $-0.0180$ & $+0.0504$ & $-0.0044$ & $+0.0530$\\
 & RE-GCN & 0.4249 & $+0.3337$ & $+0.2720$ & $+0.1184$ & $+0.2007$\\
 & TLogic & 0.4260 & $+0.3140$ & $+0.2351$ & $+0.0928$ & $+0.1714$\\
\midrule
ICEWS18 & Pair presence & 0.0469 & 0 & $+0.0212$ & 0 & $+0.0212$\\
 & Triple presence & 0.1094 & $+0.0825$ & 0 & $+0.0250$ & 0\\
 & Triple count & 0.2011 & $+0.1695$ & $+0.0710$ & $+0.0320$ & 0\\
 & CyGNet & 0.2761 & $+0.2309$ & $+0.1760$ & $+0.0882$ & $+0.1193$\\
 & Data-induced additive & 0.2003 & $+0.1264$ & $+0.1218$ & $+0.0317$ & $+0.0828$\\
 & Data-induced residual & 0.0593 & $-0.0165$ & $+0.0238$ & $-0.0054$ & $+0.0259$\\
 & RE-GCN & 0.3264 & $+0.2797$ & $+0.2365$ & $+0.1119$ & $+0.1640$\\
 & TLogic & 0.2945 & $+0.2387$ & $+0.1785$ & $+0.0765$ & $+0.1164$\\
\midrule
YAGO & Pair presence & 0.6069 & 0 & 0.0000 & 0 & 0.0000\\
 & Triple presence & 0.6263 & $+0.0273$ & 0 & $+0.0015$ & 0\\
 & Triple count & 0.8236 & $+0.1813$ & $+0.1533$ & $+0.0012$ & 0\\
 & CyGNet & 0.7280 & $+0.0814$ & $+0.0570$ & $-0.0026$ & $-0.0036$\\
 & Data-induced additive & 0.7633 & $+0.1078$ & $+0.0892$ & $+0.0075$ & $+0.0064$\\
 & Data-induced residual & 0.6458 & $-0.0122$ & $-0.0109$ & $-0.0014$ & $-0.0007$\\
\bottomrule
\end{tabular}
\end{table}

\begin{figure}[pos=!t]\centering
\includegraphics[width=\linewidth]{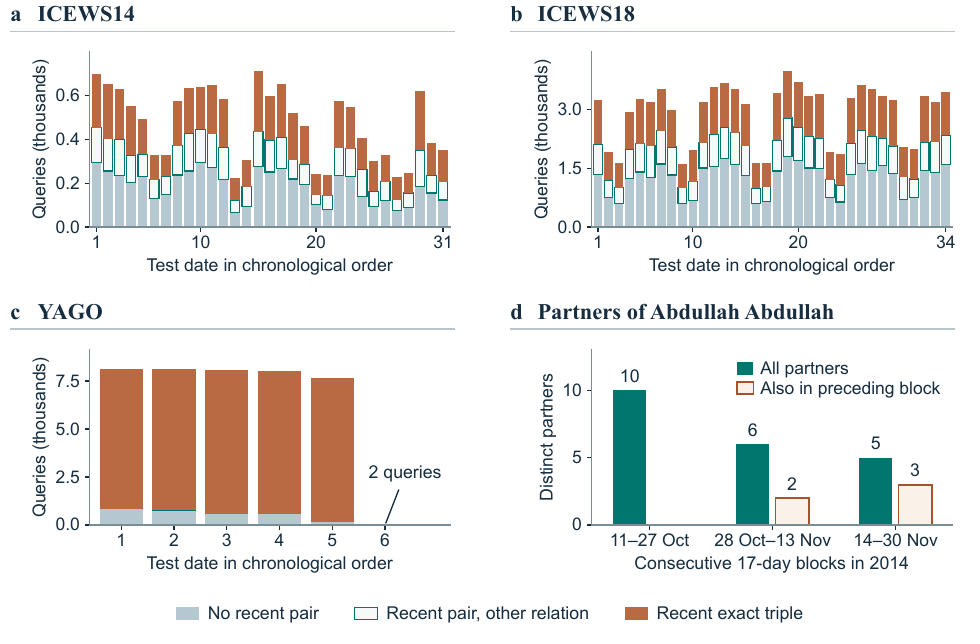}
\singlespacing
\caption{Interaction histories of test answers.
(a--c) Stacked bars count forward and inverse queries by
history state at each test timestamp. Vertical scales vary
by dataset. (d) Distinct partners of Abdullah Abdullah in
the three 17-day blocks before the NATO visit query.
Outlines count partners retained from the preceding block.}
\label{kbs:neighbourhood}
\end{figure}

To trace the R0-to-R1 reversal on ICEWS, we divided the
queries by the answer's history. Pair-only answers made up
23.6\% of the full ICEWS14 stream and 23.5\% of ICEWS18.
On YAGO, 92.7\% of queries repeated a directed triple.
The only two pair-only queries came from a single fact
(Table~\ref{kbs:history-strata} and
Fig.~\ref{kbs:neighbourhood}a--c).

These states refer to the 15\% window. Among pair-absent
queries, 2,010 of 5,794 on ICEWS14, 16,234 of 42,210 on
ICEWS18 and 24 of 2,910 on YAGO involved pairs that had
interacted earlier. A pair-only answer can likewise have
a matching triple before the window begins.

Let $Q^*$ contain the queries with peers under all four
references and $Q_a^*$ those in history state $a$ within
$Q^*$. For query $q$, let $\mu_q^{(j)}$ be the expected RR
under reference R$j$ and $d_q^{(j)}$ the observed RR minus
$\mu_q^{(j)}$. With data-induced residual scores fixed,
the observed RR cancels for each query. The change in the
mean gap on $Q^*$ is
\begin{equation}
\overline{d^{(1)}}-\overline{d^{(0)}}
=\sum_{a:\,|Q_a^*|>0}\frac{|Q_a^*|}{|Q^*|}
\left[\frac{1}{|Q_a^*|}\sum_{q\in Q_a^*}
\bigl(\mu_q^{(0)}-\mu_q^{(1)}\bigr)\right].
\label{kbs:state-sum}
\end{equation}
Each term weights the mean change within a history state
by its share of the common queries.

On ICEWS14, the 1,976 pair-only answers had a mean gap of
$-0.024263$ under R0 and $+0.187574$ under R1. Their
weighted contribution was $+0.047250$, or 95.3\% of the
total change of $+0.049590$. The 5,794 pair-absent answers
formed the majority of the common set but contributed
only $-0.000185$. On ICEWS18, the 16,483 pair-only answers
contributed $+0.031813$, or 93.7\% of the total change
of $+0.033943$. Across the two ICEWS datasets, the sample
standard deviations of the pair-only and pair-absent
contributions ranged from $1.25\times10^{-7}$ to
$6.22\times10^{-6}$ and round to zero in
Table~\ref{kbs:history-strata}.

\begin{table}[pos=!htbp]\centering
\begingroup\singlespacing
\setlength{\belowcaptionskip}{5pt}
\caption{Answer history and the R0-to-R1 change for the fixed data-induced residual. The All column counts every directed test query. The Common column counts those eligible under R0--R3. Gaps are averaged over eligible queries in each history state of the common population and then across the five fits. The final column weights the difference by the stratum's share of that population. Gap and contribution columns are rounded to four decimal places. Parentheses give the sample SD of the weighted contribution across the five fits. A dash denotes an empty intersection.}
\label{kbs:history-strata}
\fontsize{10}{14}\selectfont
\setlength{\tabcolsep}{4pt}
\begin{tabular*}{\linewidth}{@{\extracolsep{\fill}}llrrrrr@{}}\toprule
Dataset & History state & All & Common & R0 gap & R1 gap & Contribution\\\midrule
ICEWS14 & Pair absent & 5,794 & 5,794 & $-0.0001$ & $-0.0004$ & $-0.0002$ (0.0000) \\
 & Pair only & 3,480 & 1,976 & $-0.0243$ & $+0.1876$ & $+0.0473$ (0.0000) \\
 & Triple seen & 5,468 & 1,089 & $-0.0292$ & $-0.0086$ & $+0.0025$ (0.0005) \\
\midrule
ICEWS18 & Pair absent & 42,210 & 42,210 & $-0.0002$ & $-0.0003$ & $-0.0001$ (0.0000) \\
 & Pair only & 23,262 & 16,483 & $-0.0274$ & $+0.1051$ & $+0.0318$ (0.0000) \\
 & Triple seen & 33,618 & 9,954 & $-0.0243$ & $-0.0091$ & $+0.0022$ (0.0002) \\
\midrule
YAGO & Pair absent & 2,910 & 2,910 & $-0.0004$ & $-0.0004$ & $0.0000$ (0.0000) \\
 & Pair only & 2 & 0 & --- & --- & $0$ \\
 & Triple seen & 37,140 & 2,950 & $-0.0213$ & $-0.0169$ & $+0.0022$ (0.0003) \\
\bottomrule\end{tabular*}\endgroup\end{table}

Under R0, a pair-only answer competes with recent partners.
Under R1, it joins a much larger group of candidates with
no matching directed triple, including those with no recent
contact with the head. The fused score still rewards pair
recurrence. The answer can therefore outperform the expanded
group even when it ranks poorly among recent partners.

On YAGO, neither pair-only query qualified under all four
references. The common set comprised 2,910 pair-absent and
2,950 triple-seen queries, leaving no estimate of the mean
gap for pair-only answers. Repeated triples accounted for
almost all of the $+0.002226$ change.
The final YAGO timestamp contains only two directed queries,
so weighting each date equally would give one fact the
same weight as dates with thousands of queries
(Fig.~\ref{kbs:neighbourhood}c).

Abdullah Abdullah interacted with ten, six and five distinct
partners in the three consecutive 17-day blocks before
1~December~2014 (Fig.~\ref{kbs:neighbourhood}d).
NATO appeared in both later blocks. Afghanistan was the
only recorded forward visit target. This places NATO in
the pair-only state illustrated in
Fig.~\ref{v06:structured_fusion}.
The example uses the CAMEO fit. The 95.3\% and 93.7\%
shares refer to data-induced residual scores on the
common sets.

\subsection{Calibration under controlled conditions}
\label{kbs:simulation-results}

\begin{figure}[pos=!htbp]\centering
\includegraphics[width=\linewidth]{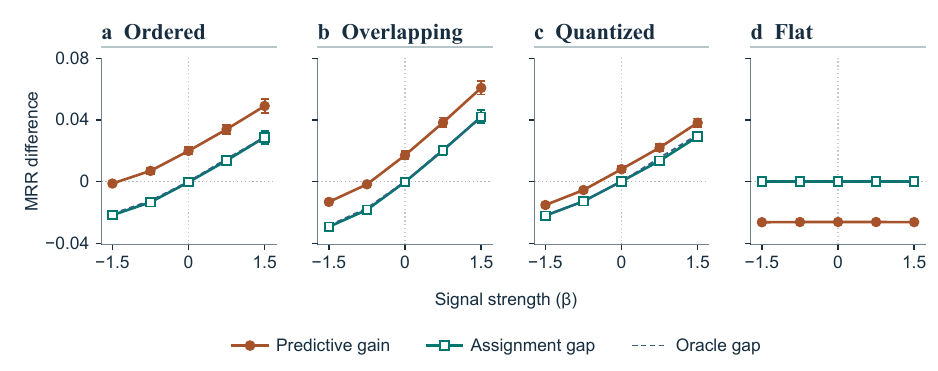}
\singlespacing
\caption{Calibration under grouped references for (a) ordered,
(b) overlapping, (c) quantized and (d) flat scores. Circles
show predictive gain, squares show the assignment gap and
dashed lines show the oracle gap. Error bars give pointwise
95\% $t$ intervals across 30 independent replicate means.}
\label{kbs:calibration}
\end{figure}

We tested whether the assignment gap tracks a known signal
within historical groups
(Fig.~\ref{kbs:calibration}). Following
Morris et al.~\cite{morris2019simulation}, we specified
the data-generating process, implementation checksums,
target contrasts and intervals before running the experiment.

Each query contained 128 candidates partitioned into
eight historical groups of 16, with a common baseline
score $b$ within each group. For a candidate with latent
signal $z\sim\mathrm{Uniform}[-1,1]$, the probability of
being the answer was proportional to
$\exp(1.2b+\beta z)$. We constructed prediction scores
from $b$ and a noisy observation of $z$ without access
to the sampled answer. Averaging each candidate's
assignment gap under the known answer probabilities
gives the oracle gap. The parameter $\beta$ controls
the association between the latent signal and answer
selection within historical groups. Positive $\beta$
favours higher values of $z$, whereas negative $\beta$
favours lower values.

We crossed five values of $\beta$ with four scoring rules
and two references (grouped and singleton). Each of 30
independent replicates used the same 256 latent queries
across all 40 configurations. We computed intervals from
replicate means (\hyperref[sup:calibration]{Supplementary Section~\ref*{sup:calibration}}).

At $\beta=0$, answer probabilities depend only on the
historical baseline score $b$. Candidates within the
same historical group are therefore equally likely to
be the answer, although probabilities differ across
groups. Conditional on the answer's group, its expected
reciprocal rank equals the uniform reassignment
expectation in Eq.~\eqref{kbs:expectation}. The oracle
assignment gap is consequently zero for every scoring
rule, regardless of how the scores order candidates
within or across groups.

Despite the absence of within-group signal, ordered,
overlapping and quantized scores improved sample MRR over
the tied baseline by 0.019864, 0.017072 and 0.008017,
respectively. Their estimated gaps were $-0.000397$,
$-0.000231$ and $+0.000116$, with all three 95\% intervals
covering zero. A retrospective calculation using the known
answer probabilities clarifies the distinction. For quantized
scores, expected MRR exceeded the tied baseline by 0.007990
and fell below uniform tie breaking by 0.012130. The oracle
gap was zero in the same setting. Both comparisons with
historical positions thus gave nonzero differences when
the answer was uniform within its group.

At $\beta=-0.75$, ordered scores retained a positive gain
of $+0.006923$ despite a negative gap of $-0.013398$
(oracle $-0.012450$). At $\beta=1.5$, all three non-flat
rules yielded positive gaps. Flat scores and singleton
references produced zero gaps in every configuration
(\hyperref[sup:simulation]{Supplementary Table~\ref*{sup:simulation}}).

Exact averaging in Eq.~\eqref{kbs:expectation} avoids
Monte Carlo sampling variance. On one Apple M4 Max worker,
we timed 200 synthetic and 16 ICEWS configurations.
At 10,000 draws, the median ratio of Monte Carlo time to
exact computation time was 9.0049 on synthetic data and
10.5882 on ICEWS for the reassignment step alone.
Including ranking and group extraction reduced both
median ratios to 1.0755
(\hyperref[sup:timing]{Supplementary Table~\ref*{sup:timing}}).

\subsection{Evaluation beyond the primary benchmarks}
\label{kbs:gdelt}
\label{kbs:author}

We first examined whether peer coverage changes the comparison
between R0 and R3 on GDELT. We transferred the ICEWS14 CAMEO
additive predictor ($b_{\mathrm{pred}}+0.25o$, seed 42) to
June 2016 GDELT events, retaining its weights, 7,128-entity
vocabulary and 51-day window. Exact matches for both country
actors and the CAMEO relation retained 0.61\% of date-matched
records. Sampling 12 forward queries per day yielded 360
queries and 555 filtered answers
(\hyperref[sup:gdelt]{Supplementary Section~\ref*{sup:gdelt}}).
This forward-only sample covers a small fraction of GDELT,
so the estimates apply to the mapped country actors.

On the 64 answers (11.5\%) eligible under all four references,
model MRR was 0.11155 against 0.05714 for pair memory.
The R0 and R3 gaps were $-0.00335$ and $+0.06852$.
The prespecified R3-minus-R0 contrast was $+0.0719$
(95\% interval $[0.0503,0.0934]$).
Across all 555 answers, model MRR was 0.18722 against
0.05433 for memory. The gaps were $+0.07304$ and $+0.03826$,
giving a contrast of $-0.0348$ ($[-0.0528,-0.0162]$).
Both intervals use 10,000 paired circular block resamples
with blocks of three dates.

The contrast thus reversed sign when we changed the set of
answers while keeping predictions fixed. A post hoc breakdown
by R3 coverage explains the reversal.
The 269 answers with peers under both R0 and R3 had a mean
contrast of $+0.0212$. The remaining 286 answers were R3
singletons. Their R3 gap was zero by construction, so their
mean contrast was the negative of their mean R0 gap,
$-0.0874$. Their contribution outweighed the positive
contrast among answers with peers.

The author--topic task provides a second test of how much
information remains within historical groups.
Using 136,013 records from Web of Science and curated
archives, we ranked 19 pollutant topics for each author's
first-author papers in 2023--2025. Rule~A used prior
first-author papers to define groups. Rule~B scored topics
using prior papers across all byline positions. Under both
rules, a paper published $d$ years before the forecast year
contributed $2^{-d/3}$ divided equally among its indexed
topics. We filtered other verified topics for the same
author and year before applying Eq.~\eqref{kbs:expectation}.

The evaluation covered 9,597 target topics in 4,264
author--years with verified targets, representing 3.13\%
of the 136,022 author--years with qualifying histories.
Rule~B raised MRR from 0.62843 to 0.68005. Reassignment
within rule~A groups yielded an expected MRR of 0.63250.
Of the total gain, $+0.00407$ remained under reassignment
and $+0.04755$ came from the assignment gap
(95\% author-clustered interval $[0.04350,0.05171]$).

Only 4,819 targets (50.21\%) had a peer under rule~A.
Their mean gap was $+0.09469$, and singletons contributed
zero. Among the 2,994 targets tied for the highest rule~A
score, rule~B achieved an MRR of 0.52847 against 0.43413
under reassignment. Filtered Hits@1 rose from the
reassignment expectation of 0.10328 to 0.22111.
The additional publication history thus helped distinguish
topics even within the leading tie.
\hyperref[sup:author]{Supplementary Section~\ref*{sup:author}} separates zero-score and
positive-score ties and reports the single-choice and
paper-deletion analyses.

\section{Discussion}

A gain in MRR over historical memory does not necessarily
imply better discrimination among candidates tied by that
memory. On YAGO, residual fusion outperformed pair memory
but fell below its R0 reassignment expectation. The ordinary
predictor showed the reverse pattern
(Fig.~\ref{kbs:residual}a).
The distinction lies in which ranks are available to each
historical group. Uniform tie breaking ($T$) keeps the
positions set by memory. HistGroup computes $\bar\mu$ from
the global ranks of the scores the model assigned to each
group. A model can therefore allocate poor positions to a
group yet give the correct answer one of its best positions.

The two residual fits in Section~\ref{kbs:gain-results}
also illustrate why the gap should accompany the answer rank.
The better-ranked peer moved from eleventh to sixth, raising
the group's mean RR above $1/12$. Both fits missed the top ten.
A change in the gap can therefore reveal a change in peer
positions even when the answer's predictive outcome is identical.

The historical reference should match the forecasting question.
NATO ranked ninth among 16 recent partners under R0. Under R1,
the same rank placed it near the top of a group of 7,127
candidates with no recorded visit in the window
(Fig.~\ref{v06:structured_fusion}).
On each ICEWS benchmark, pair-only answers accounted for
over 93\% of the R0-to-R1 change among queries eligible
under all four references. Pair memory alone can produce
a positive R1 gap by separating recent partners from
candidates with no recent contact. To assess discrimination
among familiar partners, we must compare them directly.

The fixed-weight experiment isolates score subtraction at
inference. At weight 0.25, both rules preserved memory-group
order and the remaining ties had little effect on $\bar\mu$.
This explains why the change in the assignment gap nearly
equalled the change in MRR. The sign of that change was an
empirical finding. Removing subtraction improved both MRR
and filtered Hits@1 in every fit on ICEWS14 and YAGO.
Since the two predictors fit separate base paths, isolating
the contribution of the gated correction during training
would require controlled retraining.

Coverage affects which conclusions extend to the full sample.
On GDELT, restricting the audit to answers with peers under
all four references reversed the R3-minus-R0 contrast.
In the author--topic task, only 3.13\% of qualifying
author--years had verified targets. Of those targets,
50.21\% had a peer under first-author history. Additional
publication history helped distinguish topics within these
groups, but singletons reduced the full-sample gap to about
half the gap among targets with peers.

A larger gap can also arise without any improvement in
answer ranks. In a retrospective analysis of
Smallpedia~\cite{gastinger2024tgb2}, weights of 0.25 and
0.75 gave identical answer ranks on all 128 development
queries. The gap was larger at 0.75 solely because it
lowered $\bar\mu$. Using the gap to break the development
MRR tie favoured 0.75, which yielded lower test MRR in
all five fits
(\hyperref[sup:smallpedia]{Supplementary Table~\ref*{sup:smallpedia}}).
Any selection rule based on the gap warrants independent
evaluation to guard against selection
bias~\cite{varma2006bias,cawley2010selection}.

The reassignment expectation is exact for the supplied
scores and groups. Empirical estimates remain sensitive to
training seeds, data coverage and the simulation design.
ICEWS14 and ICEWS18 share an event archive, the permutation
control used one fixed mapping within frequency strata, and
YAGO covers six annual test steps. Time-aware filtering
can leave partners recorded on adjacent dates in the
candidate list. A negative gap therefore concerns the
answer recorded at the query timestamp.

We recommend reporting MRR alongside the historical rule
and window, peer coverage, and assignment gaps for both
the full query set and the subset with peers.
Strong recurrence baselines remain essential. On YAGO,
triple-count memory achieved the highest MRR among the
methods in Table~\ref{kbs:native}, yet its R3
gap was zero by construction. Given saved scores on aligned
filtered lists, the same audit could assess how
TiRGN~\cite{li2022tirgn} and CENET~\cite{xu2023cenet}
order historical peers.

\begin{samepage}
\section{Conclusion}

An aggregate MRR gain over a historical baseline can coexist
with poor discrimination among the very candidates that
history leaves tied. HistGroup quantifies this within-group
discrimination through exact score reassignment in
$O(n\log n)$ time per query, separating predictive gains
into assignment and reassignment components.
Even when the answer's rank and the order of its peers agree
across fits, the peers' global positions can put the answer
on opposite sides of its group mean.
On both ICEWS benchmarks, switching from pair presence to
directed triple presence reverses the assignment gap of
fixed residual rankings. Among queries eligible under all
four references, familiar pairs without a matching directed
triple account for over 93\% of this change.
On ICEWS14 and YAGO, removing score subtraction improves
filtered Hits@1 in every fit at a fixed fusion weight.
By reporting the historical reference, peer coverage and
assignment gap alongside MRR, HistGroup reveals how
effectively temporal forecasters distinguish among
candidates that historical memory leaves tied.
\par
\end{samepage}

\section*{Funding}
This research did not receive any specific grant from funding agencies in the public, commercial, or not-for-profit sectors.

\section*{Data and code availability}
The ICEWS14, ICEWS18 and YAGO splits are available in the \texttt{data/} directory of the \href{https://github.com/nec-research/recurrency_baseline_tkg/tree/5f196393cf1bd7b8faa13a81ceaf1e7957319785/data}{Recurrency Baselines repository} (commit \texttt{5f19639}). The companion archive \nolinkurl{HistGroup_Reproduction_v21.zip} contains a manifest and three analysis directories. The \texttt{benchmarks/} directory provides split checksums, native memory-baseline replay code, model summaries, paired fusion results, integer-rank checks, four-reference tie comparisons, matched-rank summaries, Smallpedia results and simulation records. The \texttt{gdelt/} directory contains mapped records from the \href{https://data.gdeltproject.org/events/index.html}{GDELT 1.0 daily archive}, per-answer audit results and recomputation instructions. The \texttt{author/} directory contains paper-level vote inputs, verified targets, per-answer expectations and the replay for the author-level analysis. The README distinguishes numerical replay from model training. Full model checkpoints and complete candidate-score archives are held separately.

\section*{Declaration of competing interest}
The authors declare no competing interests.

\section*{Declaration of generative AI and AI-assisted technologies\\in the manuscript preparation process}
The authors used OpenAI Codex to assist with computational analysis, to help debug and review the code, and to help draft and edit the manuscript. The authors reviewed and edited the manuscript and take full responsibility for its content.

\newcommand{\BIBdecl}{\raggedright\interlinepenalty=10000\relax}
\begingroup
\singlespacing
\renewcommand{\bibfont}{\fontsize{10}{13}\selectfont}
\setlength{\bibsep}{3pt plus .5pt}

\endgroup
\clearpage
\setcounter{section}{0}
\setcounter{equation}{0}
\setcounter{table}{0}
\setcounter{figure}{0}
\renewcommand{\theHsection}{supp.\arabic{section}}
\renewcommand{\theHequation}{supp.\arabic{section}.\arabic{equation}}
\renewcommand{\theHfigure}{supp.\arabic{figure}}
\renewcommand{\theHtable}{supp.\arabic{table}}
\newcommand{\sourcecitation}[2]{\cite{#1}}
\newcommand{\EdgeBankSource}{\sourcecitation{poursafaei2022better}{https://doi.org/10.52202/068431-2386}}
\newcommand{\CyGNetSource}{\sourcecitation{zhu2021cygnet}{https://doi.org/10.1609/aaai.v35i5.16604}}
\newcommand{\TLogicSource}{\sourcecitation{liu2022tlogic}{https://doi.org/10.1609/aaai.v36i4.20330}}
\renewcommand{\thesection}{S\arabic{section}}
\renewcommand{\thetable}{S\arabic{table}}
\renewcommand{\thefigure}{S\arabic{figure}}
\renewcommand{\theequation}{S\arabic{equation}}
\setlength{\parindent}{0pt}\setlength{\parskip}{4pt}
\setlength{\emergencystretch}{2em}
\setlength{\tabcolsep}{5pt}
\renewcommand{\arraystretch}{1.08}
\makeatletter
\let\suppCASTable\table
\let\endsuppCASTable\endtable
\renewenvironment{table}[1][]{%
  \par\addvspace{6pt}\noindent\begin{minipage}{\linewidth}%
  \def\@float##1{\def\@captype{##1}}\let\end@float\relax
  \suppCASTable[#1]%
}{\endsuppCASTable\end{minipage}\par\addvspace{6pt}}
\makeatother
\pdfbookmark[0]{Supplementary material}{supplement}
\thispagestyle{first}
\begin{center}
{\Large\bfseries Supplementary material\par}\smallskip
{\large HistGroup: Decomposing Ranking Gains\\in Temporal Knowledge Graph Forecasting}
\end{center}

\section{Order preservation and tied ranks}\label{sup:order}
Let $b_i$ be the normalized memory score for candidate $i$, $d_i$ its correction and $s_i=b_i+\lambda d_i$. For a query with at least two distinct memory scores, let $\Delta_B$ be the smallest positive gap between adjacent score levels and $W_d=\max_i d_i-\min_i d_i$. For any $b_i>b_j$,
\[
s_i-s_j=(b_i-b_j)+\lambda(d_i-d_j)\ \geq\ \Delta_B-\lambda W_d,\qquad \lambda\geq0.
\]
A strictly positive lower bound preserves every strict memory comparison. One can also evaluate the saved scores directly. For each adjacent pair of levels, take the smallest final score in the higher group minus the largest in the lower group. Strict separation holds exactly when each such difference is positive. Equality creates a tie. A query with only one memory level has no cross-group comparison to check.

For binary memory, the average positions of the upper and lower groups differ by $n/2$ in a list of $n$ candidates, regardless of either group's size. Dividing by $n$ gives $\Delta_B=1/2$. For full-query normalized midranks $o,u$, $|o_i-u_i|\leq 1-1/n$, hence $W_{o-u}\leq2(1-1/n)$. At $\lambda=1/4$ this leaves a positive margin of at least $1/(2n)$ in real arithmetic. When memory groups retain their order, breaking a tie worsens the rank of each candidate in its lowest new subgroup. For example, take $b=(5/6,5/6,1/3)$ and $d=(-2/3,2/3,0)$ with $\lambda=0.1$. Both high-memory candidates still beat the third, but the first candidate's reciprocal rank falls from $2/3$ to $1/2$.

\begin{figure}[pos=!htbp]
\centering
\includegraphics[width=\linewidth]{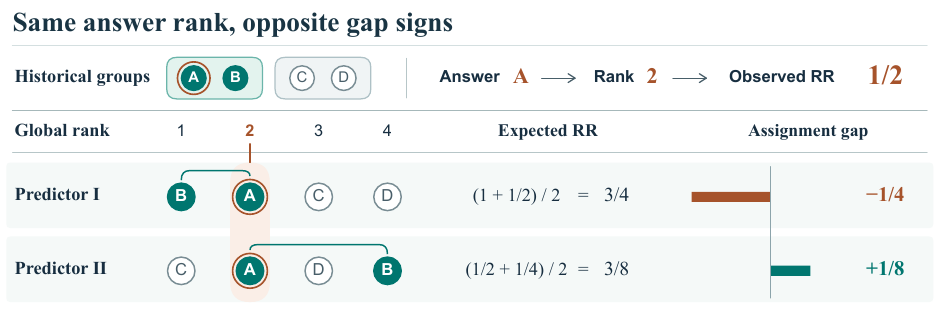}
\caption{Two predictors assign the same four distinct scores
to A, B, C and D. Both rank the correct answer A second.
Its historical peer B ranks first or fourth, so the expected
reciprocal rank of A under uniform reassignment changes from
$3/4$ to $3/8$. The assignment gap reverses sign.}
\label{sup:four}
\end{figure}

Figure~\ref{sup:four} illustrates how the position of
a historical peer affects the assignment gap.

\section{Predictor construction and benchmark protocol}\label{sup:protocol}
The ordinary predictor encodes the five preceding graph snapshots using a two-layer, width-64 relational graph network with eight basis matrices, a recurrent update and a DistMult decoder. The augmented predictor trains its own independent base path alongside a width-16 auxiliary encoder over eight historical node features (degree, weighted support, within-community connectivity, community size, recency, persistence, stability and coverage) and seven candidate features (community/type compatibility, relation-route compatibility, predicate compatibility, route support, endpoint coverage, route stability and support persistence). Feature scales are fitted on training contexts, and compatibility is estimated from historical proxies rather than supervised entity types.

All four ICEWS augmentations share this architecture, augmenting binary cross-entropy with a common objective comprising alignment (0.01), unsafe-ranking (0.001) and gate-activity (0.001) penalties; YAGO uses the data-induced condition with this common objective alone.

\textbf{Gated score and relation-group penalty.} Writing $z_{U\mid O}$ for the augmented model's base logit, $a_k$ for gate logits, $m_k$ for availability masks and $e_+,e_-$ for the learned auxiliary branch scores, the augmented logit is
\begin{equation}
\begin{gathered}
q=\prod_{k\in\{\mathrm{sem,time,sup}\}}m_k\sigma(a_k),\qquad c_0=0.5,\\
z_O=z_{U\mid O}+q c_0\tanh\!\left((0.25e_+-0.50e_-)/c_0\right),
\end{gathered}\label{v06:gate}
\end{equation}
where the three multiplicative gates modulate compatibility, temporal and support evidence from prior events, reducing identically to $z_{U\mid O}$ whenever any gate closes.

Three ICEWS augmentations additionally regularize relation embeddings using explicit relation groupings during training. Under the taxonomy condition, relations are grouped by the two-digit prefix of their Conflict and Mediation Event Observations (CAMEO) code~\sourcecitation{cameo2012manual}{https://github.com/openeventdata/Dictionaries/blob/master/CAMEO.Manual.1.1b3.tex}, mapping 229 of 230 forward relations on ICEWS14 and 255 of 256 on ICEWS18 (including one documented alias per period) and restricting the penalty to mapped relations $K$. With embedding dimension $d$ and relation embedding $w_r^{(\delta)}$ in direction $\delta\in\{0,1\}$, the hierarchy penalty is
\begin{equation}
L_H=\frac{1}{2|K|d}\sum_{\delta=0}^1\sum_{r\in K}
\left\|w_r^{(\delta)}-\bar{w}_{c(r)}^{(\delta)}\right\|_2^2 ,
\label{v06:hierarchy}
\end{equation}
where $\bar{w}_{c(r)}^{(\delta)}$ denotes the group mean for $c(r)$ in direction $\delta$. Two matched controls preserve parameter counts, group sizes and penalty weights while altering group membership, either filling identically sized groups in training-frequency order or permuting group assignments within ten frequency deciles under a single fixed mapping across all five seeds (permutation seed 20260912). All three grouped conditions add $0.01L_H+0.01L_I$ to the common objective, where $L_I$ penalizes the mean squared difference between forward and inverse relation embeddings, whereas the data-induced condition omits $L_H$ and $L_I$.

Following a five-day history warm-up, ICEWS14 and ICEWS18 epochs span 299 and 235 target training days, respectively. Adapted CyGNet trains separate directional models with copy weights of 0.5 on ICEWS14 and 0.8 on ICEWS18, while TLogic uses one mined rule set per period. On ICEWS, adapted RE-GCN incorporates a static entity-name lexical graph (without dated provenance for actor labels), selecting checkpoints by raw development MRR as in the original codebase before evaluating under our shared filtered, average-tie protocol. On YAGO, ordinary and augmented predictors share paired initializations and minibatch orders across epochs (totalling 20 neural fits alongside directional CyGNet), with fusion weights selected independently per seed.

\clearpage
\section{Predictive comparisons on complete test streams}\label{sup:performance}
Neural rows report five-fit means across all directed test queries, with Tables~\ref{sup:ice14} and~\ref{sup:ice18} covering all 17 original settings per ICEWS period (Tables~\ref{sup:ice14}--\ref{sup:yago} retain main-text citation numbers; see \hyperref[kbs:models]{Table~\ref*{kbs:models}} for RE-GCN and \nolinkurl{benchmarks/section_5_3/full_stream_models.csv} for complete R0--R3 tables).
\begin{table}[pos=!htbp]\centering\small
\caption{Complete ICEWS14 test results across the original 17 settings. The common, seed-42 development choice was 0.25 for each additive and residual weight. SD denotes the sample standard deviation of seed-level MRR. The fixed baseline and the single TLogic fit have no estimated training-seed SD.}\label{sup:ice14}
\begin{tabular}{lrrrrr}
\toprule
Method & MRR & Seed SD & Hits@1 & Hits@3 & Hits@10 \\
\midrule
EdgeBank B~\EdgeBankSource{} & 0.099984 & -- & 0.018112 & 0.097748 & 0.270045 \\
Ordinary U & 0.095326 & 0.004747 & 0.040876 & 0.097477 & 0.205684 \\
Data-induced O & 0.094616 & 0.008660 & 0.041840 & 0.095645 & 0.201913 \\
Frequency O & 0.097480 & 0.007795 & 0.043603 & 0.098888 & 0.206851 \\
CAMEO O & 0.099184 & 0.008304 & 0.043820 & 0.101099 & 0.212020 \\
Permuted O & 0.094530 & 0.008218 & 0.041568 & 0.095618 & 0.201438 \\
B + $\alpha$U & 0.284635 & 0.002018 & 0.183123 & 0.328259 & 0.495306 \\
Data-induced residual & 0.125647 & 0.004521 & 0.050685 & 0.132791 & 0.292294 \\
Data-induced additive fusion & 0.288838 & 0.004674 & 0.188075 & 0.333822 & 0.494139 \\
Frequency residual & 0.124285 & 0.006310 & 0.050142 & 0.129806 & 0.290435 \\
Frequency additive & 0.289722 & 0.002853 & 0.189269 & 0.335124 & 0.495007 \\
CAMEO residual & 0.122110 & 0.006804 & 0.048772 & 0.127812 & 0.285470 \\
CAMEO additive & 0.289580 & 0.003013 & 0.189038 & 0.334324 & 0.495984 \\
Permuted residual & 0.125952 & 0.004607 & 0.050956 & 0.132804 & 0.293868 \\
Permuted additive & 0.288744 & 0.003870 & 0.187600 & 0.334880 & 0.495143 \\
TLogic~\TLogicSource{} (one fit) & 0.425994 & -- & 0.331909 & 0.475580 & 0.607516 \\
Adapted CyGNet~\CyGNetSource{} & 0.388867 & 0.000734 & 0.289309 & 0.437281 & 0.584710 \\
\bottomrule
\end{tabular}
\end{table}

\begin{table}[pos=!htbp]\centering\small
\caption{Complete ICEWS18 test results across the original 17 settings. The additive weights were 1. The residual weights were 0.25, 0.50, 0.50 and 0.25 for the data-induced, frequency, CAMEO and permuted conditions.}\label{sup:ice18}
\begin{tabular}{lrrrrr}
\toprule
Method & MRR & Seed SD & Hits@1 & Hits@3 & Hits@10 \\
\midrule
EdgeBank B~\EdgeBankSource{} & 0.046885 & -- & 0.006005 & 0.034877 & 0.121556 \\
Ordinary U & 0.107120 & 0.006467 & 0.051654 & 0.109254 & 0.219374 \\
Data-induced O & 0.110153 & 0.005816 & 0.054201 & 0.113047 & 0.223958 \\
Frequency O & 0.110802 & 0.004363 & 0.054930 & 0.113804 & 0.224010 \\
CAMEO O & 0.107801 & 0.007498 & 0.052845 & 0.109878 & 0.219590 \\
Permuted O & 0.110918 & 0.009589 & 0.054520 & 0.114262 & 0.225609 \\
B + $\alpha$U & 0.197980 & 0.003972 & 0.111892 & 0.222795 & 0.379740 \\
Data-induced residual & 0.059319 & 0.002923 & 0.018704 & 0.052235 & 0.140133 \\
Data-induced additive fusion & 0.200324 & 0.002763 & 0.113243 & 0.227086 & 0.382965 \\
Frequency residual & 0.058306 & 0.002114 & 0.017935 & 0.051160 & 0.138325 \\
Frequency additive & 0.200905 & 0.002948 & 0.114201 & 0.227294 & 0.383756 \\
CAMEO residual & 0.059287 & 0.003250 & 0.018470 & 0.052247 & 0.140781 \\
CAMEO additive & 0.199873 & 0.003669 & 0.113249 & 0.225841 & 0.383219 \\
Permuted residual & 0.058764 & 0.003665 & 0.018361 & 0.051598 & 0.138745 \\
Permuted additive & 0.200557 & 0.004347 & 0.113600 & 0.226760 & 0.383050 \\
TLogic~\TLogicSource{} (one fit) & 0.294534 & -- & 0.201423 & 0.334807 & 0.481603 \\
Adapted CyGNet~\CyGNetSource{} & 0.276098 & 0.000225 & 0.179225 & 0.312694 & 0.469827 \\
\bottomrule
\end{tabular}
\end{table}

\begin{table}[pos=!htbp]\centering\small
\caption{YAGO results across all 40,052 directed test queries in each of five fits. The last column compares the observed MRR with within-group reassignment under R0. The dash marks the fixed baseline. The six native timestamps support a descriptive comparison.}\label{sup:yago}
\begin{tabular}{lrrrr}\toprule
Method & MRR & Seed SD & Expected MRR under R0 & Assign. gap \\
\midrule
Historical memory (EdgeBank)~\EdgeBankSource{} & 0.606950 & -- & 0.606950 & 0.000000 \\
Ordinary predictor & 0.508191 & 0.019869 & 0.430401 & 0.077790 \\
Augmented (data-induced) & 0.513846 & 0.009229 & 0.434700 & 0.079146 \\
Residual fusion & 0.645763 & 0.002211 & 0.658013 & -0.012250 \\
Additive ordinary & 0.760850 & 0.002559 & 0.655038 & 0.105812 \\
Data-induced additive fusion & 0.763254 & 0.003551 & 0.655445 & 0.107809 \\
CyGNet~\CyGNetSource{} & 0.728015 & 0.000427 & 0.646629 & 0.081386 \\
\bottomrule\end{tabular}
\end{table}

\textbf{Fixed weight.} Fixing the fusion weight at 0.25 on YAGO, removing subtraction improved MRR by 0.11857, 0.11261, 0.11978, 0.11738 and 0.11843 across seeds 42--46, and by 0.11403--0.12029 when leaving out each of the six test timestamps in turn. Note that the sixth timestamp contains two directed queries, and the Harvard University query is archived as zero-indexed query 621 in \nolinkurl{benchmarks/intervention/}.

\textbf{Taxonomy control.} Comparing CAMEO against the frequency-matched permutation yielded an MRR difference of $-0.003842$ at weight 0.25 on ICEWS14 (95\% interval $[-0.008258,+0.000161]$). On ICEWS18, five-fit daily means favoured CAMEO on all 34 dates, with overall differences of $+0.00195$ at weight 0.25 and $+0.00166$ at weight 0.50 (pointwise 95\% intervals $[-0.00005,0.00524]$ and $[-0.00011,0.00457]$ when resampling seeds, or $[0.00184,0.00208]$ and $[0.00152,0.00181]$ across 10,000 three-date circular block draws with seeds held fixed).

\section{Reference coverage, group sizes and historical horizons}\label{sup:hist}
Across the presence (R0, R1) and count (R2, R3) references, the four-reference common intersections comprise 8,859, 68,647 and 5,860 directed queries per fit on ICEWS14, ICEWS18 and YAGO. On the two ICEWS common sets, pair memory alone attains R1 gaps of $+0.030642$ and $+0.018664$; note also that non-constant group scores can still yield an exact zero gap on individual queries (Table~\ref{sup:coverage}).
\begin{table}[pos=!htbp]\centering\small
\caption{Five-seed mean coverage and assignment gaps for the data-induced residual. $C$ is the fraction with a non-singleton answer group. $L$ is the fraction with nonzero gap. Variable-support coverage lies between $L$ and $C$. Common denotes the intersection of all four eligibility masks.}\label{sup:coverage}
\begin{tabular}{llrrrrr}\toprule
Dataset & Ref. & $C$ (\%) & $L$ (\%) & Full gap & Non-singleton gap & Common gap \\\midrule
ICEWS14 & R0 & 98.19 & 98.18 & -0.018026 & -0.018358 & -0.009077 \\
ICEWS14 & R1 & 90.93 & 90.88 & +0.050352 & +0.055374 & +0.040513 \\
ICEWS14 & R2 & 64.19 & 64.15 & -0.004435 & -0.006909 & -0.006972 \\
ICEWS14 & R3 & 75.95 & 75.91 & +0.052987 & +0.069768 & +0.040636 \\
ICEWS18 & R0 & 99.40 & 99.40 & -0.016473 & -0.016572 & -0.010211 \\
ICEWS18 & R1 & 96.25 & 96.18 & +0.023846 & +0.024776 & +0.023732 \\
ICEWS18 & R2 & 73.37 & 73.31 & -0.005407 & -0.007370 & -0.007204 \\
ICEWS18 & R3 & 82.58 & 82.48 & +0.025880 & +0.031339 & +0.023840 \\
YAGO & R0 & 56.95 & 56.56 & -0.012250 & -0.021511 & -0.010931 \\
YAGO & R1 & 52.67 & 52.22 & -0.010857 & -0.020615 & -0.008704 \\
YAGO & R2 & 15.25 & 15.18 & -0.001381 & -0.009055 & -0.004965 \\
YAGO & R3 & 14.64 & 14.59 & -0.000676 & -0.004615 & -0.004971 \\
\bottomrule\end{tabular}
\end{table}

Historical neighbourhoods are reconstructed over forward and inverse queries using strictly prior events, removing other same-date true answers only at evaluation (\nolinkurl{HistGroup_Reproduction_v21.zip} provides date-level state counts). On YAGO, the single window-recent pair seen solely under another relation produces two directed queries, neither eligible under all four references. Table~\ref{sup:sizes} reports answer-group size quantiles across references, and Table~\ref{sup:blocks} details circular-block bootstrap intervals across the four audit horizons at fixed predictions and evaluation answers.

\begin{table}[pos=!htbp]\centering\small
\caption{Distribution of answer-group sizes across all directed queries, including singletons. Linear interpolation gives the quantiles. Sizes and eligibility masks are identical across seeds.}\label{sup:sizes}
\begin{tabular}{llrrrr}\toprule
Dataset & Ref. & Mean & Median & 90th percentile & Maximum \\\midrule
ICEWS14 & R0 & 2821.7 & 90.0 & 7127.0 & 7128 \\
ICEWS14 & R1 & 4485.1 & 7124.0 & 7128.0 & 7128 \\
ICEWS14 & R2 & 2797.0 & 5.0 & 7127.0 & 7128 \\
ICEWS14 & R3 & 4483.2 & 7124.0 & 7128.0 & 7128 \\
ICEWS18 & R0 & 9864.8 & 337.0 & 23031.0 & 23033 \\
ICEWS18 & R1 & 15221.0 & 23027.0 & 23033.0 & 23033 \\
ICEWS18 & R2 & 9798.1 & 17.0 & 23031.0 & 23033 \\
ICEWS18 & R3 & 15215.4 & 23027.0 & 23033.0 & 23033 \\
YAGO & R0 & 775.4 & 2.0 & 20.0 & 10623 \\
YAGO & R1 & 775.8 & 2.0 & 20.0 & 10623 \\
YAGO & R2 & 772.4 & 1.0 & 3.0 & 10623 \\
YAGO & R3 & 772.9 & 1.0 & 3.0 & 10623 \\
\bottomrule\end{tabular}
\end{table}

\begin{table}[pos=!htbp]\centering\small
\caption{CAMEO assignment gaps under four pair-presence horizons. Each interval uses 10,000 paired circular-block resamples with query weighting. The block length is in dates. All predictions are fixed across horizons.}\label{sup:blocks}
\begin{tabular}{llrrrr}\toprule
Dataset & Window & Block & Point & Lower & Upper \\
\midrule
ICEWS14 & 0.05 & 3 & 0.017400 & 0.013216 & 0.021978 \\
ICEWS14 & 0.15 & 3 & -0.021563 & -0.026818 & -0.015756 \\
ICEWS14 & 0.30 & 3 & 0.015859 & 0.010457 & 0.021989 \\
ICEWS14 & infinite & 3 & 0.060875 & 0.055018 & 0.067606 \\
ICEWS14 & 0.05 & 7 & 0.017400 & 0.013767 & 0.021791 \\
ICEWS14 & 0.15 & 7 & -0.021563 & -0.026874 & -0.015661 \\
ICEWS14 & 0.30 & 7 & 0.015859 & 0.010466 & 0.022055 \\
ICEWS14 & infinite & 7 & 0.060875 & 0.054951 & 0.067900 \\
ICEWS18 & 0.05 & 3 & 0.005690 & 0.004062 & 0.007096 \\
ICEWS18 & 0.15 & 3 & -0.014750 & -0.017927 & -0.012277 \\
ICEWS18 & 0.30 & 3 & 0.004130 & 0.000955 & 0.006631 \\
ICEWS18 & infinite & 3 & 0.029794 & 0.026653 & 0.032375 \\
ICEWS18 & 0.05 & 7 & 0.005690 & 0.004089 & 0.006991 \\
ICEWS18 & 0.15 & 7 & -0.014750 & -0.017934 & -0.012266 \\
ICEWS18 & 0.30 & 7 & 0.004130 & 0.000937 & 0.006679 \\
ICEWS18 & infinite & 7 & 0.029794 & 0.026677 & 0.032357 \\
\bottomrule\end{tabular}
\end{table}

\section{Controlled calibration and computation time}\label{sup:calibration}
In the synthetic calibration study, each query partitions 128 candidates into eight 16-candidate groups with baseline levels $b_i=g_i/7$ ($g_i\in\{0,\dots,7\}$), independent uniform draws $z_i,e_i\sim\mathrm{Uniform}[-1,1]$, observed noisy signal $x_i=z_i+0.5e_i$, and true-answer sampling probabilities proportional to $\exp(1.2b_i+\beta z_i)$. Without accessing the sampled label, the four scoring modes evaluate $b+0.03x$ (ordered), $b+0.35x$ (overlapping), $b+0.35x$ rounded to the nearest multiple of 0.25 with ties to even (quantized), and constant zero (flat).

Writing $h_i$ for candidate $i$'s global average-tie reciprocal rank and $\bar h_{G(i)}$ for its reference-group mean, the oracle assignment gap integrates $h_i-\bar h_{G(i)}$ against the exact multinomial answer probabilities, vanishing identically at $\beta=0$. Sharing 256 latent query draws across configurations within each of the 30 independent replicates, Table~\ref{sup:simulation} reports replicate-level pointwise 95\% intervals under grouped references; under singleton references, all 20 observed gaps, intervals and oracle values are identically zero while predictive gains remain unchanged (all 1,200 replicate summaries are archived).
\begin{table}[pos=!htbp]\centering\small
\caption{Grouped-reference calibration. Gain compares observed MRR with baseline MRR. Gap compares observed and reassigned MRR. Lower and Upper are the limits of the pointwise 95\% interval for the observed assignment gap across 30 independent replicate means. The oracle integrates over the known label probabilities.}\label{sup:simulation}
\begin{tabular}{rlrrrrr}\toprule
$\beta$ & Score mode & Gain & Gap & Lower & Upper & Oracle gap \\\midrule
-1.5 & ordered & -0.001302 & -0.021792 & -0.023341 & -0.020242 & -0.020900 \\
-1.5 & overlap & -0.013205 & -0.029361 & -0.030921 & -0.027800 & -0.028600 \\
-1.5 & quantized & -0.015232 & -0.022171 & -0.023526 & -0.020815 & -0.021710 \\
-1.5 & flat & -0.026404 & +0.000000 & +0.000000 & +0.000000 & +0.000000 \\
-0.75 & ordered & +0.006923 & -0.013398 & -0.015209 & -0.011586 & -0.012450 \\
-0.75 & overlap & -0.001819 & -0.018323 & -0.020143 & -0.016504 & -0.017213 \\
-0.75 & quantized & -0.005521 & -0.012766 & -0.014139 & -0.011393 & -0.012948 \\
-0.75 & flat & -0.026262 & +0.000000 & +0.000000 & +0.000000 & +0.000000 \\
0 & ordered & +0.019864 & -0.000397 & -0.002470 & +0.001675 & +0.000000 \\
0 & overlap & +0.017072 & -0.000231 & -0.002550 & +0.002088 & +0.000000 \\
0 & quantized & +0.008017 & +0.000116 & -0.001731 & +0.001962 & +0.000000 \\
0 & flat & -0.026226 & +0.000000 & +0.000000 & +0.000000 & +0.000000 \\
0.75 & ordered & +0.033926 & +0.013662 & +0.011133 & +0.016192 & +0.014742 \\
0.75 & overlap & +0.038324 & +0.020284 & +0.017151 & +0.023417 & +0.020904 \\
0.75 & quantized & +0.021973 & +0.013469 & +0.011089 & +0.015849 & +0.015444 \\
0.75 & flat & -0.026260 & +0.000000 & +0.000000 & +0.000000 & +0.000000 \\
1.5 & ordered & +0.049015 & +0.028691 & +0.024617 & +0.032765 & +0.028857 \\
1.5 & overlap & +0.060757 & +0.042036 & +0.037812 & +0.046259 & +0.041445 \\
1.5 & quantized & +0.038159 & +0.029147 & +0.026461 & +0.031833 & +0.030401 \\
1.5 & flat & -0.026316 & +0.000000 & +0.000000 & +0.000000 & +0.000000 \\
\bottomrule\end{tabular}
\end{table}

\begin{table}[pos=!htbp]\centering\small
\caption{Monte Carlo time divided by exact time. Ratios use per-configuration medians over five repetitions. Quartiles summarize variation across configurations. The empirical configurations comprise four ICEWS queries under four references.}\label{sup:timing}
\begin{tabular}{lllrrr}\toprule
Source & Timed phase & MC draws & Median ratio & Q1--Q3 & Exact faster \\\midrule
Synthetic & Core & 100 & 3.9641 & 2.3150--4.4617 & 200/200 \\
Synthetic & Core & 1,000 & 4.4513 & 2.6999--4.9091 & 200/200 \\
Synthetic & Core & 10,000 & 9.0049 & 7.2537--13.7733 & 200/200 \\
Synthetic & End to end & 100 & 1.0256 & 1.0023--1.1162 & 153/200 \\
Synthetic & End to end & 1,000 & 1.0330 & 1.0064--1.1560 & 166/200 \\
Synthetic & End to end & 10,000 & 1.0755 & 1.0262--1.3590 & 193/200 \\
Real & Core & 100 & 3.2241 & 2.1377--3.5726 & 16/16 \\
Real & Core & 1,000 & 3.7213 & 2.4326--4.0788 & 16/16 \\
Real & Core & 10,000 & 10.5882 & 6.6229--12.0236 & 16/16 \\
Real & End to end & 100 & 1.0141 & 0.9969--1.0396 & 12/16 \\
Real & End to end & 1,000 & 1.0295 & 1.0160--1.0453 & 14/16 \\
Real & End to end & 10,000 & 1.0755 & 1.0350--1.1541 & 16/16 \\
\bottomrule\end{tabular}
\end{table}

Whereas exact auditing computes the arithmetic mean of saved reciprocal ranks across the answer's peer group directly, Monte Carlo draws peers uniformly with replacement from that same support. Because core timing starts after global tie-aware ranking and peer extraction while end-to-end timing includes both shared preparation stages, the two ratio families in Table~\ref{sup:timing} naturally occupy different scales.

\section{Smallpedia development selection and test replay}\label{sup:mechanism}
Expressing each $n$-candidate normalized midrank as $X_i/(2n)$ with integer numerator $X_i=2\#\{j:x_j<x_i\}+\#\{j:x_j=x_i\}+1$, let $B_i$, $O_i$ and $U_i$ denote the resulting integers for memory, augmented and ordinary scores. At weight $k/4$, sorting by $4B_i+k(O_i-U_i)$ recovers the exact rational ordering without floating-point rounding artifacts: whereas original floating-point arithmetic broke exact mathematical ties, exact integer ordering yields identical development answer ranks across weights 0.25, 0.50 and 0.75 (Table~\ref{sup:smallpedia}), with development assignment gaps of 0.015009, 0.015009 and 0.015443. Consequently, selecting the smallest tied weight by development MRR chooses 0.25, whereas breaking near-ties (within 0.002 MRR) by maximizing $\Delta_{\mathrm{assign}}$ selects 0.75 due to its lower reassignment expectation, degrading test MRR across seeds.
\begin{table}[pos=!htbp]\centering\small
\caption{Corrected Smallpedia case. Development contains 128 queries and each test seed uses the same 2,048-query panel. Violations count queries with a failure of strict group separation at 0.75. Worsened answers count ranks worse at 0.75 than at 0.25. The order-preserving rule matches 0.25 on every observed answer.}\label{sup:smallpedia}
\begin{tabular}{lrrrr}\toprule
Split / seed & Order violations & Worsened answers & MRR, 0.75 & MRR, 0.25 / guard \\\midrule
DEV / 42 & 4 & 0 & 0.499564 & 0.499564 \\
TEST / 42 & 88 & 9 & 0.414384 & 0.415761 \\
TEST / 43 & 257 & 38 & 0.394072 & 0.401754 \\
TEST / 44 & 102 & 42 & 0.404761 & 0.407659 \\
TEST / 45 & 1,707 & 1,111 & 0.178927 & 0.434361 \\
TEST / 46 & 582 & 128 & 0.387989 & 0.410334 \\
\midrule
TEST mean & -- & -- & 0.356027 & 0.413974 \\
\bottomrule\end{tabular}
\end{table}

Across all five fits on the inspected test panel, enforcing baseline memory-group order before sorting within groups by the residual reproduces the 0.25 answer ranks on every query; both the original floating-point and integer-corrected records are archived.

\clearpage
\section{Candidate-level record for the ICEWS14 visit query}\label{sup:case}
\begin{figure}[pos=!ht]\centering
\includegraphics[width=\linewidth,height=.69\textheight,keepaspectratio]{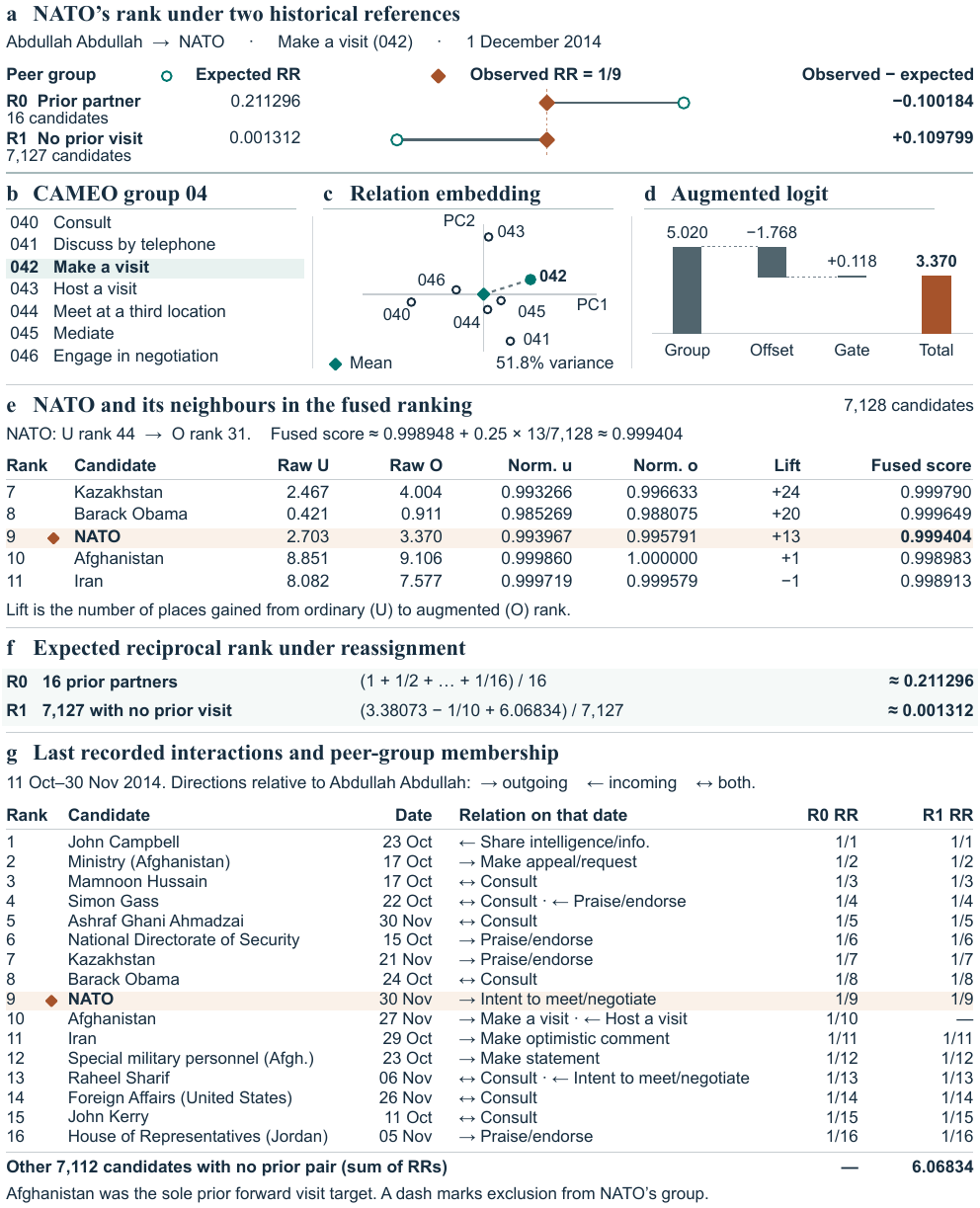}
\caption{Candidate-level results for the ICEWS14 visit query (CAMEO residual, seed 42). (a) NATO's observed and expected reciprocal ranks. (b--d) CAMEO group 04 relations, their embedding projection and contributions to NATO's augmented logit. (e) Scores at ranks 7--11. (f) Expectations under pair and visit presence. (g) Prior partners by fused rank and latest interaction date. The last row sums reciprocal ranks for the 7,112 candidates with no prior pair interaction.}\label{sup:query}
\end{figure}

Figure~\ref{sup:query} shows how the two historical references change the comparison for the same visit prediction.
\clearpage
\section{External evaluation on GDELT}\label{sup:gdelt}
\textbf{Sampling and timing.} Transferring the ICEWS14 CAMEO additive predictor ($b_{\mathrm{pred}}+0.25o$, seed 42) to the \href{https://data.gdeltproject.org/events/index.html}{GDELT 1.0 daily archive}, we retained records whose event and ingestion dates both matched the archive date and whose two country actors and CAMEO relation mapped identically onto the frozen ICEWS14 vocabulary (note that underlying news wires in GDELT and ICEWS can overlap). Across 5,965,008 date-matched rows in June 2016, 36,336 (0.61\%) satisfied the vocabulary filter, collapsing after within-day deduplication to 15,294 distinct facts across 10,119 day--head--relation combinations. Sampling the first 12 forward combinations per day under a fixed hash and retaining all observed tails evaluates country-level tail prediction on the next archival batch using histories built from strictly earlier batches.

\textbf{Fixed-ranking audit.} Across the resulting 360 queries and 555 observed answer records, we filtered same-day alternative answers, ranked candidates by exact additive midrank scores with global average-tie ranks, and built 51-day candidate histories including inverse edges (verified against a second independent implementation across all 2,220 reference expectations). Requiring an answer peer under all four references retained 64 common answers across 62 queries, with observed MRR of 0.11155 versus 0.18722 across all 555 answers.

\begin{table}[pos=!htbp]\centering\small
\caption{Fixed-ranking GDELT audit. Expected denotes MRR under reassignment. Gap is observed minus expected MRR. Peers counts answers with a non-singleton group in the full panel. All 64 common answers have peers under every reference.}\label{sup:gdeltrefs}
\begin{tabular}{lrrrrr}\toprule
& & \multicolumn{2}{c}{All 555 answers} & \multicolumn{2}{c}{64 common answers}\\
Reference & Peers & Expected & Gap & Expected & Gap\\\midrule
R0 pair presence & 555 & 0.11418 & $+0.07304$ & 0.11490 & $-0.00335$\\
R1 triple presence & 537 & 0.13635 & $+0.05087$ & 0.05472 & $+0.05683$\\
R2 pair count & 74 & 0.18603 & $+0.00118$ & 0.11277 & $-0.00122$\\
R3 triple count & 269 & 0.14896 & $+0.03826$ & 0.04303 & $+0.06852$\\\bottomrule
\end{tabular}
\end{table}

The primary R3-minus-R0 gap contrast was $+0.07187$ on the common set (95\% interval $+0.05027$ to $+0.09341$). Across all answers it was $-0.03478$ ($-0.05279$ to $-0.01617$). In a post-hoc breakdown, the 269 answers with an R0 and an R3 peer contributed $269/555\times0.02123$ to the latter mean. The 286 R3 singletons contributed $286/555\times(-0.08745)$. The additive predictor and forward-only panel differ from the data-induced residual and two prediction directions used in the ICEWS comparison.

\clearpage
\subsection*{Exploratory analyses of historical-fact deletion}
To contrast HistGroup's post-hoc reassignment audit on fixed scores with pre-prediction input interventions on the same June GDELT panel, we also evaluated whether deleting a single influential historical fact prior to scoring improves forecasting.

\textbf{Forecasting after deletion.} Across the same 360 queries, we compared the intact additive predictor against a label-blind rule trained on earlier ICEWS and GDELT records and tuned through March. For each query, the rule decides whether to delete the admissible positive-gradient history fact contributing most to the top-versus-runner-up logit margin and rescore the 7,128 candidates. Unlike the per-answer filtered midranks in the fixed-ranking audit above, neural scores here were formed once per query prior to answer filtering.

\begin{table}[pos=!htbp]\centering\small
\caption{Forecasting on the same June panel. Top-1 counts queries with a correct first choice (360 queries). Filtered MRR weights each of the 555 answers equally.}\label{sup:gdeltforecast}
\begin{tabular}{lrr}\toprule
Method & Top-1 count & Filtered MRR\\\midrule
Intact additive predictor & 31 & 0.18722\\
Delete the selected fact on every query & 34 & 0.19031\\
Label-blind retain-or-delete rule & 35 & 0.18990\\
TLogic (transferred ICEWS14 rules) & 155 & 0.49477\\
Time-decayed recurrence & 162 & 0.52289\\
Recurrence plus intact predictor & 162 & 0.52289\\
Recurrence plus retain-or-delete predictor & 162 & 0.52289\\\bottomrule
\end{tabular}
\end{table}

We also tested whether the blind score could distinguish helpful from harmful facts. Deletion increased mean answer reciprocal rank on 42 questions (harmful fact), decreased it on 31 (helpful fact) and left it unchanged on 287. On the 73 questions with a nonzero effect, the AUROC was 0.546 (95\% interval 0.392 to 0.692). The direction of a fact's effect was therefore unresolved in June.

The blind rule corrected five first choices and lost one. Its MRR gain over the intact model was $+0.00268$ (95\% interval $-0.00026$ to $+0.00627$). Even choosing retrospectively between the two rankings for each query could yield at most 40 first-choice hits. The recurrence baseline gave equal weight to three-day half-life counts for the directed triple and for the entity pair across relations, with a 51-day lookback. TLogic used the earlier archive history and its frozen ICEWS14 rules and fallback. To test for incremental information, we mixed the recurrence score with the reciprocal candidate rank of the neural predictor. Both the intact and blind predictors selected zero neural weight on the April--May development panel (732 queries, nine candidate weights). Both mixtures consequently reproduced the June recurrence ranking. The blind rule yielded no forecasting advantage over either strong comparator.

\clearpage
\textbf{What the selected fact explains.} Extending this deletion check across all five ICEWS14 fits (seeds 42--46) on the first six sampled June queries per day (180 queries), we used the five-snapshot gradient of the top-versus-runner-up logit margin to pick a key historical record prior to revealing the answer. Deleting both its forward and inverse edges and recomputing memory and neural scores tests whether the original top-1 prediction is displaced and how observed answer ranks shift. We compared each key deletion against a fixed-hash standard control (matching day, forward relation and endpoint overlap with the query head, top choice and runner-up; 180 pairs per fit) and a strict control additionally matching directed head/tail roles (32 to 60 pairs per fit), weighting the five fits equally and resampling three-day circular blocks.

\begin{table}[pos=!htbp]\centering\small
\caption{Loss of the original first choice after deleting the selected fact or a matched control. The final column reports the paired rate difference in percentage points, with its 95\% date-block interval. The middle row applies the standard control to the subset with a strict match.}\label{sup:gdeltdeletion}
\begin{tabular}{lrrr}\toprule
Control and population & Key (\%) & Control (\%) & Difference (pp)\\\midrule
Standard, all matched & 30.78 & 3.00 & $27.78$ [25.33, 30.33]\\
Standard, strict subset & 27.09 & 4.21 & $22.88$ [17.37, 28.30]\\
Strict, strict subset & 27.09 & 7.02 & $20.06$ [14.88, 25.65]\\\bottomrule
\end{tabular}
\end{table}

Deleting the key record displaced the model's top choice more often than deleting the strict control in every fit (across 243 strict fit--question pairs). On true observed answers, however, the mean reciprocal-rank difference between strict-control and key deletion was $-0.00054$ (95\% interval $-0.00857$ to $+0.00694$), confirming that gradient-selected facts explain the predictor's initial choice, even when wrong, rather than true-answer gain. Across the 1,800 pairwise seed comparisons (ten seed pairs across 180 queries), two fits picked the same key fact only 32 times and shared an initial top choice 85 times (with seven overlapping on both), showing that supporting facts are highly checkpoint-specific. On a 9~June query asking with whom France expressed intent to cooperate (the earliest query in seed-42 sampling order where key deletion displaced the top choice while strict control preserved it), seed~42 ranked Canada first. Deleting an 8~June Vietnam--Canada consultation promoted Thailand ahead of Canada, whereas deleting a same-day Haiti--Canada consultation left Canada first, while the true answer, Iran, remained sixth throughout.

\clearpage
\section{Tracing changes in the first-ranked pollutant topic}\label{sup:author}
\textbf{Population and scoring.} Applying HistGroup post hoc to an environmental literature corpus compiled from Web of Science exports and previously curated project records, we evaluated annual forecasts (2023--2025) over the corpus's 19 indexed pollutant topics per author. An author's most recent prior first-author paper anchored disambiguation (breaking ties by DOI order and requiring corroborating coauthors, affiliations or persistent identifiers for additional records). Each DOI was counted at most once per author--year under its earliest known online or issue year, excluding papers published online in an earlier year from later issue-year targets.

For forecast year $y$, each prior paper from year $u<y$ contributed $2^{-(y-u)/3}$ votes split evenly across its recorded pollutant labels under either first-author history (rule~A) or full-byline history (rule~B), locking scores before target matching. Among 136,022 author--years with qualifying history, 4,264 had at least one verified first-author target paper (spanning 3,656 distinct normalized author names), with first-choice accuracy intervals computed via 20,000 author-clustered bootstrap draws and fixed label order breaking ties within $10^{-12}$ of the maximum.

\textbf{Primary filtered ranking.} Treating each of the 9,597 verified targets as an answer record, we filtered same-author--year co-targets, rounded A and B scores to 12 decimal places for reproducible ties, and averaged B's global tie-aware reciprocal ranks across candidates sharing the target's A score (using 10,000 author-clustered percentile bootstrap draws for the 95\% gap interval). The 4,819 non-singleton targets averaged $+0.09469$ while singletons contributed zero. Within the 2,994 targets (across 1,933 distinct author--years) tied at the top A score after filtering, 1,109 tied at zero and 1,885 at a positive A score. Under filtered average-rank Hits@1 (where top ties score zero), rule~B reached 0.52881 versus 0.45618 for rule~A and 0.48140 under within-A reassignment (gap $+0.04741$), matching our benchmark audit implementation within $10^{-7}$ on every target.

\textbf{Secondary one-choice analysis.} Distinct from filtered average-rank MRR, Table~\ref{sup:author-annual} evaluates a single operational choice per author--year over all 19 unfiltered labels using frozen label order to break ties.

\begin{table}\centering\small
\caption{Paired first-choice outcomes by forecast year. A uses first-author history and B uses all byline positions. A gain is a miss under A and a hit under B. A loss is a hit under A and a miss under B.}\label{sup:author-annual}
\begin{tabular}{lrrrrrr}
\toprule
Year & Scored & A correct & B correct & Gains & Losses & Net\\
\midrule
2023 & 1,339 & 1,078 & 1,121 & 70 & 27 & $+43$\\
2024 & 1,398 & 1,106 & 1,157 & 85 & 34 & $+51$\\
2025 & 1,527 & 1,202 & 1,256 & 84 & 30 & $+54$\\
\midrule
Total & 4,264 & 3,386 & 3,534 & 239 & 91 & $+148$\\
\bottomrule
\end{tabular}
\end{table}

\textbf{Ties and publication dates.} Breaking top ties uniformly at random yielded an expected net gain of 143.62 correct choices. Across the 2,203 author--years where both rules already produced unique maxima, B corrected 38 choices and displaced 32, whereas crediting any hit across the entire tied top set yields 3,886 for A versus 3,817 for B (reflecting tie size rather than single-choice precision). Restricting evaluation to the 2,337 author--years with both strong identity corroboration and a confirmed online date inside the forecast year yielded 129 corrections against 53 displacements.

\clearpage
\textbf{Which paper changed the first choice?} Whenever rules A and B picked different top labels, we deleted the single coauthored paper contributing the largest vote margin in favour of B's choice over A's (breaking ties by DOI order) and rescored. Deletion reversed 59 of the 91 losses and 136 of the 239 gains, showing that historical votes alone identify the pivotal paper while subsequent first-author outcomes determine whether that shift helped or hurt.

Selecting the earliest 2023 case alphabetically by normalized author name in each outcome direction (requiring unique maxima under A and B, a unique pivotal paper with strong identity support, and a single strongly corroborated target paper dated by issue year where online dates were absent) yields two contrasting ozone-to-PM$_{2.5}$ shifts:

\textit{A change that recovered the target topic.} For Stephanie M. Holm, first-author history gave ozone 0.794 votes versus 0.157 for PM$_{2.5}$, whereas full-byline history raised PM$_{2.5}$ to 1.201. Her fourth-author \href{https://doi.org/10.3390/ijerph192013554}{study of PM$_{2.5}$ and low birth weight} supplied 0.794 of those votes, without which PM$_{2.5}$ drops to 0.407 below ozone, matching her \href{https://doi.org/10.1289/EHP10812}{2023 first-author paper} on prenatal PM$_{2.5}$ exposure and childhood cognition.

\textit{A change that displaced the target topic.} For Ling Huang, first-author votes favoured ozone over PM$_{2.5}$ (1.124 versus 0.842), whereas full-byline votes tipped the ranking to 2.532 versus 2.644. Deleting a sixth-author \href{https://doi.org/10.3390/atmos12010078}{paper on PM$_{2.5}$ prediction} lowered PM$_{2.5}$ to 2.014 and restored ozone ahead of her \href{https://doi.org/10.5194/acp-23-14919-2023}{2023 first-author paper} on soil nitric oxide emissions and surface ozone formation (displayed votes are rounded to three decimals after ranking).

\clearpage
\section{Ranking references and numerical precision}\label{sup:audit}
For each row of \hyperref[kbs:models]{Table~\ref*{kbs:models}}, Panel A, $T$ breaks memory ties uniformly at fixed group positions. HistGroup ($\bar\mu$) reassigns each group's actual model scores, preserving their global ranks and ties. On both ICEWS14 and YAGO, the ordinary predictor gave opposite signs in every fit.

\begin{table}\centering\small\renewcommand{\arraystretch}{1.01}
\caption{Retrospective comparison of all 19 settings. $M$ denotes observed MRR. Bold pairs of differences have opposite signs. Values are rounded after subtraction.}\label{sup:comparison}
\begin{tabular*}{\linewidth}{@{\extracolsep{\fill}}llrrrrr@{}}\toprule
Dataset & Predictor & $M$ & $T$ & $\bar\mu$ & $M-T$ & $M-\bar\mu$\\\midrule
ICEWS14 & Ordinary & 0.09533 & 0.14371 & 0.02177 & $\mathbf{-0.04838}$ & $\mathbf{+0.07355}$\\
 & Ordinary additive & 0.28463 & 0.14371 & 0.14371 & $+0.14092$ & $+0.14092$\\
 & Data-induced residual & 0.12565 & 0.14371 & 0.14367 & $-0.01806$ & $-0.01803$\\
 & Data-induced additive & 0.28884 & 0.14371 & 0.14371 & $+0.14513$ & $+0.14513$\\
 & CyGNet & 0.38887 & 0.14371 & 0.09211 & $+0.24516$ & $+0.29675$\\
 & RE-GCN & 0.42487 & 0.14371 & 0.09122 & $+0.28116$ & $+0.33366$\\
 & TLogic & 0.42599 & 0.14371 & 0.11200 & $+0.28228$ & $+0.31399$\\
\midrule
ICEWS18 & Ordinary & 0.10712 & 0.07582 & 0.01787 & $+0.03130$ & $+0.08925$\\
 & Ordinary additive & 0.19798 & 0.07582 & 0.07403 & $+0.12216$ & $+0.12395$\\
 & Data-induced residual & 0.05932 & 0.07582 & 0.07579 & $-0.01650$ & $-0.01647$\\
 & Data-induced additive & 0.20032 & 0.07582 & 0.07395 & $+0.12451$ & $+0.12637$\\
 & CyGNet & 0.27610 & 0.07582 & 0.04519 & $+0.20028$ & $+0.23091$\\
 & RE-GCN & 0.32638 & 0.07582 & 0.04666 & $+0.25057$ & $+0.27972$\\
 & TLogic & 0.29453 & 0.07582 & 0.05581 & $+0.21872$ & $+0.23872$\\
\midrule
YAGO & Ordinary & 0.50819 & 0.65971 & 0.43040 & $\mathbf{-0.15151}$ & $\mathbf{+0.07779}$\\
 & Ordinary additive & 0.76085 & 0.65971 & 0.65504 & $+0.10114$ & $+0.10581$\\
 & Data-induced residual & 0.64576 & 0.65971 & 0.65801 & $-0.01394$ & $-0.01225$\\
 & Data-induced additive & 0.76325 & 0.65971 & 0.65544 & $+0.10355$ & $+0.10781$\\
 & CyGNet & 0.72801 & 0.65971 & 0.64663 & $+0.06831$ & $+0.08139$\\
\bottomrule
\end{tabular*}\end{table}

\textbf{Full-stream precision check.} We replayed all filtered queries at weight 0.25 using the saved component scores for seeds 42--46. Using the integer midrank numerators defined in Section~\ref{sup:mechanism}, we ranked candidates by $4B_i+O_i-U_i$, $4B_i+U_i$ and $4B_i+O_i$, eliminating spurious tie breaks from floating-point subtraction while retaining identical average-tie ranks and reciprocal precision.

\begin{table}\centering\small\renewcommand{\arraystretch}{1.01}
\caption{Changing the arithmetic at fixed weight. Counts refer to query--fit pairs. The last two columns give the MRR gain from switching from residual fusion to augmented addition.}\label{sup:precision}
\begin{tabular*}{\linewidth}{@{\extracolsep{\fill}}lrrrrr@{}}\toprule
 & & \multicolumn{2}{c}{Residual changes} & \multicolumn{2}{c}{MRR gain}\\
\cmidrule(lr){3-4}\cmidrule(lr){5-6}
Dataset & Pairs & Answer rank & Hits@1 status & Float64 & Integer order\\\midrule
ICEWS14 & 73,710 & 5,598 & 2 & $+0.167469$ & $+0.167475$\\
YAGO & 200,260 & 2,438 & 5 & $+0.117354$ & $+0.117360$\\\bottomrule
\end{tabular*}\end{table}

Neither additive rule changed any answer rank. With integer ordering, all five fits on each dataset still gained MRR and Hits@1 when subtraction was removed. The Harvard and Bancroft ranks remained $(2,1)$ under residual fusion and $(1,3)$ under augmented addition. Under the original arithmetic, 11,296 of 11,307 recovered first choices on ICEWS14 and 34,131 of 35,088 on YAGO displaced a strictly higher-scoring rival. The remaining recoveries resolved ties at the top.

\textbf{Enumeration.} Across all inputs with one to four candidates, binary histories and three-level score vectors (1,554 cases with the first candidate correct), exhaustive within-group permutations reproduced \hyperref[kbs:expectation]{Eq.~(\ref*{kbs:expectation})} of the main text for reciprocal rank and Hits@1, 3 and 10 within $10^{-12}$ at matched precision.

\clearpage
\textbf{Retrospective comparisons across historical references.}
For each reference $R$, we rank candidates by the historical
score alone. If $h$ candidates score higher than the answer and
$m$ candidates share its score, uniform tie breaking gives
$m^{-1}\sum_{j=h+1}^{h+m}1/j$. Averaging over filtered queries
gives $T_R$. In contrast, $\bar\mu_R$ averages reciprocal ranks
at the positions assigned by the fitted predictor. We hold the
predictor, filtered lists and recorded answers fixed across R0--R3.
The prediction baseline remains pair memory.

\begin{table}\centering\small
\caption{Uniform tie-breaking expectations and sign disagreements
for the 19 settings in Table~\ref{sup:comparison}. Each count
compares $M-T_R$ with $M-\bar\mu_R$. The same settings recur
across rows.}\label{sup:refcontrast}
\begin{tabular*}{\linewidth}{@{\extracolsep{\fill}}lrrrrrrr@{}}
\toprule
&\multicolumn{3}{c}{$T_R$}&\multicolumn{4}{c}{Opposite signs / settings}\\
\cmidrule(lr){2-4}\cmidrule(lr){5-8}
& ICEWS14 & ICEWS18 & YAGO & ICEWS14 & ICEWS18 & YAGO & Total\\
\midrule
R0 & 0.143711 & 0.075815 & 0.659706 & 1/7 & 0/7 & 1/5 & 2/19\\
R1 & 0.215731 & 0.137105 & 0.674954 & 2/7 & 2/7 & 1/5 & 5/19\\
R2 & 0.312991 & 0.206642 & 0.824586 & 3/7 & 3/7 & 3/5 & 9/19\\
R3 & 0.276884 & 0.207986 & 0.826498 & 2/7 & 4/7 & 3/5 & 9/19\\
\bottomrule
\end{tabular*}\end{table}

In each of the 25 disagreements, $T_R>M>\bar\mu_R$ in all five fits.
All 28 combinations involving CyGNet, RE-GCN or TLogic agreed in
sign. The 76 comparisons reuse predictions and queries.

\textbf{Fixed answer ranks.} We compared all ten unordered pairs
of fits within each model. A comparison requires at least one
historical peer and identical answer midranks globally and within
the group. A reversal requires one gap below $-10^{-6}$ and the
other above $10^{-6}$. Counts are descriptive because fits and
queries recur across pairs.

\begin{table}\centering\small
\caption{Sign reversals / matched query--fit-pair comparisons.
Residual denotes data-induced residual fusion. Matching holds
the answer's two ranks fixed. Other members may change order.}
\label{sup:rankmatch}
\begin{tabular*}{\linewidth}{@{\extracolsep{\fill}}llrrrr@{}}
\toprule
Dataset & Model & R0 & R1 & R2 & R3\\
\midrule
ICEWS14 & Residual & 1/8,857 & 89/5,904 & 46/2,268 & 16/5,092\\
 & CyGNet & 135/68,237 & 201/58,411 & 115/28,681 & 87/39,533\\
ICEWS18 & Residual & 1/28,501 & 262/17,481 & 299/9,412 & 138/15,690\\
 & CyGNet & 639/348,665 & 1,096/323,605 & 773/178,074 & 798/223,124\\
YAGO & Residual & 90/47,304 & 56/38,150 & 47/4,180 & 47/3,707\\
 & CyGNet & 148/156,299 & 63/139,234 & 98/21,022 & 98/19,171\\
\bottomrule
\end{tabular*}\end{table}

For R2, the residual reversals involved 42, 276 and 36 distinct
queries on ICEWS14, ICEWS18 and YAGO. Requiring both absolute
gaps to exceed 0.01 left 14, 130 and 34 comparisons, respectively.
The example in the main text uses forward ICEWS14 test row 146
(one-based), seeds 43 and 46. All three group members retained
their relative order. The companion archive reports both matching
criteria for all five predictors fitted five times on all three
datasets in Table~\ref{sup:comparison}.

\textbf{Calibration at zero signal.} In a post hoc calculation
at $\beta=0$, we weighted the eight groups by their known answer
probabilities, proportional to $\exp(1.2g/7)$ for $g=0,\ldots,7$.
The tied baseline and uniform tie-breaking expectations were
0.041758 and 0.061877. Quantized scores averaged 0.049748 under
the same probabilities, with zero oracle gap. Table~\ref{sup:simulation}
instead reports empirical gains for sampled answers.


\begin{thebibliography}{99}
\BIBdecl\urlstyle{same}
\newcommand{\KBSreference}[2]{\bibitem{#1}#2}
\KBSreference{wang2017kge}{
Q.~Wang, Z.~Mao, B.~Wang, and L.~Guo, ``\href{https://doi.org/10.1109/tkde.2017.2754499}{Knowledge graph embedding: A survey of approaches and applications},'' \emph{IEEE Transactions on Knowledge and Data Engineering}, vol.~29, no.~12, pp.~2724--2743, 2017.
}

\KBSreference{guan2023event}{
S.~Guan, X.~Cheng, L.~Bai, F.~Zhang, Z.~Li, Y.~Zeng, X.~Jin, and J.~Guo, ``\href{https://doi.org/10.1109/TKDE.2022.3180362}{What is event knowledge graph: A survey},'' \emph{IEEE Transactions on Knowledge and Data Engineering}, vol.~35, no.~7, pp.~7569--7589, 2023.
}

\KBSreference{poursafaei2022better}{
F.~Poursafaei, S.~Huang, K.~Pelrine, and R.~Rabbany, ``\href{https://doi.org/10.52202/068431-2386}{Towards better evaluation for dynamic link prediction},'' \emph{Advances in Neural Information Processing Systems}, vol.~35, pp.~32928--32941, 2022.
}

\KBSreference{gastinger2024tgb2}{
J.~Gastinger, S.~Huang, M.~Galkin, E.~Loghmani, A.~Parviz, F.~Poursafaei,
  J.~Danovitch, E.~Rossi, I.~Koutis, H.~Stuckenschmidt, R.~Rabbany, and
  G.~Rabusseau, ``\href{https://doi.org/10.52202/079017-4450}{TGB 2.0: A benchmark for learning on temporal knowledge graphs and heterogeneous graphs},'' \emph{Advances in Neural Information Processing Systems}, vol.~37, pp.~140199--140229, 2024.
}

\KBSreference{mcsherry2008ties}{
F.~McSherry and M.~Najork, ``\href{https://doi.org/10.1007/978-3-540-78646-7_38}{Computing information retrieval performance measures efficiently in the presence of tied scores},'' \emph{Advances in Information Retrieval (ECIR), Lecture Notes in Computer Science}, vol.~4956, pp.~414--421, 2008.
}

\KBSreference{sun2020reevaluation}{
Z.~Sun, S.~Vashishth, S.~Sanyal, P.~Talukdar, and Y.~Yang, ``\href{https://doi.org/10.18653/v1/2020.acl-main.489}{A re-evaluation of knowledge graph completion methods},'' \emph{Proceedings of the 58th Annual Meeting of the Association for Computational Linguistics}, pp.~5516--5522, 2020.
}

\KBSreference{hoyt2022rank}{
C.~T. Hoyt, M.~Berrendorf, M.~Galkin, V.~Tresp, and B.~M. Gyori, ``\href{https://arxiv.org/abs/2203.07544}{A unified framework for rank-based evaluation metrics for link prediction in knowledge graphs},'' \emph{Workshop on Graph Learning Benchmarks, The Web Conference (arXiv:2203.07544v2)}, 2022.
}

\KBSreference{liben2007link}{
D.~Liben-Nowell and J.~Kleinberg, ``\href{https://doi.org/10.1002/asi.20591}{The link-prediction problem for social networks},'' \emph{Journal of the American Society for Information Science and Technology}, vol.~58, no.~7, pp.~1019--1031, 2007.
}

\KBSreference{shi2015fabric}{
F.~Shi, J.~G.~Foster, and J.~A.~Evans, ``\href{https://doi.org/10.1016/j.socnet.2015.02.006}{Weaving the fabric of science: Dynamic network models of science's unfolding structure},'' \emph{Social Networks}, vol.~43, pp.~73--85, 2015.
}

\KBSreference{foster2015innovation}{
J.~G.~Foster, A.~Rzhetsky, and J.~A.~Evans, ``\href{https://doi.org/10.1177/0003122415601618}{Tradition and Innovation in Scientists' Research Strategies},'' \emph{American Sociological Review}, vol.~80, no.~5, pp.~875--908, 2015.
}

\KBSreference{saha2022ties}{
S.~Saha, D.~Roy, and M.~Mitra, ``\href{https://doi.org/10.1145/3529372.3533291}{On modifying evaluation measures to deal with ties in ranked lists},'' \emph{Proceedings of the 22nd ACM/IEEE Joint Conference on Digital Libraries}, pp.~1--4, 2022.
}

\KBSreference{rossi2021comparative}{
A.~Rossi, D.~Barbosa, D.~Firmani, A.~Matinata, and P.~Merialdo, ``\href{https://doi.org/10.1145/3424672}{Knowledge Graph Embedding for Link Prediction: A Comparative Analysis},'' \emph{ACM Transactions on Knowledge Discovery from Data}, vol.~15, no.~2, pp.~1--49, art.~14, 2021.
}

\KBSreference{debeer2020conditional}{
D.~Debeer and C.~Strobl, ``\href{https://doi.org/10.1186/s12859-020-03622-2}{Conditional permutation importance revisited},'' \emph{BMC Bioinformatics}, vol.~21, art.~307, 2020.
}

\KBSreference{gauvin2022randomized}{
L.~Gauvin, M.~G{\'e}nois, M.~Karsai, M.~Kivel{\"a}, T.~Takaguchi, E.~Valdano,
  and C.~L. Vestergaard, ``\href{https://doi.org/10.1137/19M1242252}{Randomized reference models for temporal networks},'' \emph{SIAM Review}, vol.~64, no.~4, pp.~763--830, 2022.
}

\KBSreference{karsai2011burst}{
M.~Karsai, M.~Kivelä, R.~K.~Pan, K.~Kaski, J.~Kertész, A.-L.~Barabási, and J.~Saramäki, ``\href{https://doi.org/10.1103/physreve.83.025102}{Small but slow world: How network topology and burstiness slow down spreading},'' \emph{Physical Review E}, vol.~83, no.~2, art.~025102, 2011.
}

\KBSreference{huang2026strikingness}{
R.~Huang, S.~Zhang, and W.~Wei, ``\href{https://doi.org/10.24963/ijcai.2026/432}{Strikingness-aware evaluation for temporal knowledge graph reasoning},'' \emph{Proceedings of the Thirty-Fifth International Joint Conference on Artificial Intelligence}, pp.~3881--3889, 2026.
}

\KBSreference{fei2026proximity}{
Y.~Fei, Y.~Zheng, L.~Yi, and Z.~Wei, ``\href{https://arxiv.org/abs/2610.38385v2}{Revisiting temporal link prediction through structural proximity},'' \emph{arXiv preprint arXiv:2610.38385v2}, 2026.
}

\KBSreference{trivedi2017evolve}{
R.~Trivedi, H.~Dai, Y.~Wang, and L.~Song, ``\href{https://proceedings.mlr.press/v70/trivedi17a.html}{Know-Evolve: Deep Temporal Reasoning for Dynamic Knowledge Graphs},'' \emph{Proceedings of the 34th International Conference on Machine Learning, PMLR}, vol.~70, pp.~3462--3471, 2017.
}

\KBSreference{jin2020recurrent}{
W.~Jin, M.~Qu, X.~Jin, and X.~Ren, ``\href{https://doi.org/10.18653/v1/2020.emnlp-main.541}{Recurrent event network: Autoregressive structure inference over temporal knowledge graphs},'' \emph{Proceedings of the 2020 Conference on Empirical Methods in Natural Language Processing (EMNLP)}, pp.~6669--6683, 2020.
}

\KBSreference{wu2020temp}{
J.~Wu, M.~Cao, J.~C.~K. Cheung, and W.~L. Hamilton, ``\href{https://doi.org/10.18653/v1/2020.emnlp-main.462}{TeMP: Temporal message passing for temporal knowledge graph completion},'' \emph{Proceedings of the 2020 Conference on Empirical Methods in Natural Language Processing (EMNLP)}, pp.~5730--5746, 2020.
}

\KBSreference{li2021regcn}{
Z.~Li, X.~Jin, W.~Li, S.~Guan, J.~Guo, H.~Shen, Y.~Wang, and X.~Cheng, ``\href{https://doi.org/10.1145/3404835.3462963}{Temporal knowledge graph reasoning based on evolutional representation learning},'' \emph{Proceedings of the 44th International ACM SIGIR Conference on Research and Development in Information Retrieval}, pp.~408--417, 2021.
}

\KBSreference{hu2024rgtga}{
J.~Hu, Y.~Zhu, F.~Teng, and T.~Li, ``\href{https://doi.org/10.1016/j.knosys.2024.112280}{Temporal knowledge graph reasoning based on relation graphs and time-guided attention mechanism},'' \emph{Knowledge-Based Systems}, vol.~301, art.~112280, 2024.
}

\KBSreference{han2021xerte}{
Z.~Han, P.~Chen, Y.~Ma, and V.~Tresp, ``\href{https://www.dbs.ifi.lmu.de/~tresp/papers/explainable_subgraph_reasoning.pdf}{Explainable Subgraph Reasoning for Forecasting on Temporal Knowledge Graphs},'' \emph{International Conference on Learning Representations}, 2021.
}

\KBSreference{sun2021traveler}{
H.~Sun, J.~Zhong, Y.~Ma, Z.~Han, and K.~He, ``\href{https://doi.org/10.18653/v1/2021.emnlp-main.655}{TimeTraveler: Reinforcement Learning for Temporal Knowledge Graph Forecasting},'' \emph{Proceedings of the 2021 Conference on Empirical Methods in Natural Language Processing}, pp.~8306--8319, 2021.
}

\KBSreference{liu2022tlogic}{
Y.~Liu, Y.~Ma, M.~Hildebrandt, M.~Joblin, and V.~Tresp, ``\href{https://doi.org/10.1609/aaai.v36i4.20330}{TLogic: Temporal logical rules for explainable link forecasting on temporal knowledge graphs},'' \emph{Proceedings of the AAAI Conference on Artificial Intelligence}, vol.~36, no.~4, pp.~4120--4127, 2022.
}

\KBSreference{tipnn2024}{
H.~Dong, P.~Wang, M.~Xiao, Z.~Ning, P.~Wang, and Y.~Zhou, ``\href{https://doi.org/10.1016/j.artint.2024.104085}{Temporal inductive path neural network for temporal knowledge graph reasoning},'' \emph{Artificial Intelligence}, vol.~329, art.~104085, 2024.
}

\KBSreference{zhu2021cygnet}{
C.~Zhu, M.~Chen, C.~Fan, G.~Cheng, and Y.~Zhang, ``\href{https://doi.org/10.1609/aaai.v35i5.16604}{Learning from history: Modeling temporal knowledge graphs with sequential copy-generation networks},'' \emph{Proceedings of the AAAI Conference on Artificial Intelligence}, vol.~35, no.~5, pp.~4732--4740, 2021.
}

\KBSreference{li2022tirgn}{
Y.~Li, S.~Sun, and J.~Zhao, ``\href{https://doi.org/10.24963/ijcai.2022/299}{TiRGN: Time-Guided Recurrent Graph Network with Local-Global Historical Patterns for Temporal Knowledge Graph Reasoning},'' \emph{Proceedings of the Thirty-First International Joint Conference on Artificial Intelligence}, pp.~2152--2158, 2022.
}

\KBSreference{xu2023cenet}{
Y.~Xu, J.~Ou, H.~Xu, and L.~Fu, ``\href{https://doi.org/10.1609/aaai.v37i4.25601}{Temporal Knowledge Graph Reasoning with Historical Contrastive Learning},'' \emph{Proceedings of the AAAI Conference on Artificial Intelligence}, vol.~37, no.~4, pp.~4765--4773, 2023.
}

\KBSreference{tang2024gtrl}{
X.~Tang and L.~Chen, ``\href{https://doi.org/10.1109/tkde.2023.3334165}{GTRL: An entity group-aware temporal knowledge graph representation learning method},'' \emph{IEEE Transactions on Knowledge and Data Engineering}, vol.~36, no.~9, pp.~4707--4721, 2024.
}

\KBSreference{yang2017neurallp}{
F.~Yang, Z.~Yang, and W.~W. Cohen, ``\href{https://proceedings.neurips.cc/paper/2017/hash/0e55666a4ad822e0e34299df3591d979-Abstract.html}{Differentiable learning of logical rules for knowledge base reasoning},'' \emph{Advances in Neural Information Processing Systems}, vol.~30, 2017.
}

\KBSreference{guo2016kale}{
S.~Guo, Q.~Wang, L.~Wang, B.~Wang, and L.~Guo, ``\href{https://doi.org/10.18653/v1/d16-1019}{Jointly embedding knowledge graphs and logical rules},'' \emph{Proceedings of the 2016 Conference on Empirical Methods in Natural Language Processing}, pp.~192--202, 2016.
}

\KBSreference{guo2018ruge}{
S.~Guo, Q.~Wang, L.~Wang, B.~Wang, and L.~Guo, ``\href{https://doi.org/10.1609/aaai.v32i1.11918}{Knowledge graph embedding with iterative guidance from soft rules},'' \emph{Proceedings of the AAAI Conference on Artificial Intelligence}, vol.~32, no.~1, pp.~4816--4823, 2018.
}

\KBSreference{chen2021owl}{
J.~Chen, P.~Hu, E.~Jim{\'e}nez-Ruiz, O.~M.~Holter, D.~Antonyrajah, and I.~Horrocks, ``\href{https://doi.org/10.1007/s10994-021-05997-6}{OWL2Vec*: embedding of OWL ontologies},'' \emph{Machine Learning}, vol.~110, pp.~1813--1845, 2021.
}

\KBSreference{kulmanov2022deepgo}{
M.~Kulmanov and R.~Hoehndorf, ``\href{https://doi.org/10.1093/bioinformatics/btac256}{DeepGOZero: improving protein function prediction from sequence and zero-shot learning based on ontology axioms},'' \emph{Bioinformatics}, vol.~38, suppl.~1, pp.~i238--i245, 2022.
}

\KBSreference{shariatmadari2025conceptdrift}{
A.~H. Shariatmadari, A.~Jafari, S.~Guo, S.~Srinivasan, N.~C. Sheffield,
A.~Zhang, and K.~Jha, ``\href{https://doi.org/10.1093/bioinformatics/btaf563}{ConceptDrift: leveraging spatial, temporal and semantic evolution of biomedical concepts for hypothesis generation},'' \emph{Bioinformatics}, vol.~41, no.~11, art.~btaf563, 2025.
}

\KBSreference{yi2025tgbseq}{
L.~Yi, J.~Peng, Y.~Zheng, F.~Mo, Z.~Wei, Y.~Ye, Z.~Yue, and Z.~Huang, ``\href{https://proceedings.iclr.cc/paper_files/paper/2025/hash/db5ca61dbc08cf5143c05ad2d1b0b2ca-Abstract-Conference.html}{TGB-Seq Benchmark: Challenging Temporal GNNs with Complex Sequential Dynamics},'' \emph{International Conference on Learning Representations}, 2025.
}

\KBSreference{yi2025craft}{
L.~Yi, R.~Lei, F.~Mo, Y.~Zheng, Z.~Wei, and Y.~Ye, ``\href{https://doi.org/10.52202/085713-0084}{Future Link Prediction Without Memory or Aggregation},'' \emph{Advances in Neural Information Processing Systems}, vol.~38, pp.~2347--2375, 2025.
}

\KBSreference{winkler2014perm}{
A.~M.~Winkler, G.~R.~Ridgway, M.~A.~Webster, S.~M.~Smith, and T.~E.~Nichols, ``\href{https://doi.org/10.1016/j.neuroimage.2014.01.060}{Permutation inference for the general linear model},'' \emph{NeuroImage}, vol.~92, pp.~381--397, 2014.
}

\KBSreference{hemerik2018exact}{
J.~Hemerik and J.~Goeman, ``\href{https://doi.org/10.1007/s11749-017-0571-1}{Exact testing with random permutations},'' \emph{TEST}, vol.~27, no.~4, pp.~811--825, 2018.
}

\KBSreference{geiger2025causal}{
A.~Geiger, D.~Ibeling, A.~Zur, M.~Chaudhary, S.~Chauhan, J.~Huang, A.~Arora, Z.~Wu, N.~Goodman, C.~Potts, and T.~Icard, ``\href{https://www.jmlr.org/papers/v26/23-0058.html}{Causal abstraction: A theoretical foundation for mechanistic interpretability},'' \emph{Journal of Machine Learning Research}, vol.~26, no.~83, pp.~1--64, 2025.
}

\KBSreference{gastinger2024baselines}{
J.~Gastinger, C.~Meilicke, F.~Errica, T.~Sztyler, A.~Sch{\"u}lke, and
  H.~Stuckenschmidt, ``\href{https://doi.org/10.24963/ijcai.2024/444}{History repeats itself: A baseline for temporal knowledge graph forecasting},'' \emph{Proceedings of the Thirty-Third International Joint Conference on Artificial Intelligence}, pp.~4016--4024, 2024.
}

\KBSreference{boschee2015icews}{
E.~Boschee, J.~Lautenschlager, S.~O'Brien, S.~Shellman, J.~Starz, and M.~Ward, ``\href{https://doi.org/10.7910/DVN/28075}{ICEWS Coded Event Data},'' \emph{Harvard Dataverse, dataset}, 2015.
}

\KBSreference{mahdisoltani2015yago3}{
F.~Mahdisoltani, J.~Biega, and F.~M. Suchanek, ``\href{https://www.cidrdb.org/cidr2015/Papers/CIDR15_Paper1.pdf}{YAGO3: A Knowledge Base from Multilingual Wikipedias},'' \emph{Conference on Innovative Data Systems Research}, 2015.
}

\KBSreference{bordes2013transe}{
A.~Bordes, N.~Usunier, A.~Garcia-Duran, J.~Weston, and O.~Yakhnenko, ``\href{https://proceedings.neurips.cc/paper/2013/hash/1cecc7a77928ca8133fa24680a88d2f9-Abstract.html}{Translating Embeddings for Modeling Multi-relational Data},'' \emph{Advances in Neural Information Processing Systems}, vol.~26, 2013.
}

\KBSreference{krichene2020sampled}{
W.~Krichene and S.~Rendle, ``\href{https://doi.org/10.1145/3394486.3403226}{On Sampled Metrics for Item Recommendation},'' \emph{Proceedings of the 26th ACM SIGKDD International Conference on Knowledge Discovery \& Data Mining}, pp.~1748--1757, 2020.
}

\KBSreference{li2023pitfalls}{
J.~Li, H.~Shomer, H.~Mao, S.~Zeng, Y.~Ma, N.~Shah, J.~Tang, and D.~Yin, ``\href{https://doi.org/10.52202/075280-0169}{Evaluating Graph Neural Networks for Link Prediction: Current Pitfalls and New Benchmarking},'' \emph{Advances in Neural Information Processing Systems}, vol.~36, pp.~3853--3866, 2023.
}

\KBSreference{huang2023tgb}{
S.~Huang, F.~Poursafaei, J.~Danovitch, M.~Fey, W.~Hu, E.~Rossi, J.~Leskovec, M.~Bronstein, G.~Rabusseau, and R.~Rabbany, ``\href{https://doi.org/10.52202/075280-0099}{Temporal Graph Benchmark for Machine Learning on Temporal Graphs},'' \emph{Advances in Neural Information Processing Systems}, vol.~36, pp.~2056--2073, 2023.
}

\KBSreference{schlichtkrull2018rgcn}{
M.~Schlichtkrull, T.~N. Kipf, P.~Bloem, R.~van~den Berg, I.~Titov, and
  M.~Welling, ``\href{https://doi.org/10.1007/978-3-319-93417-4_38}{Modeling relational data with graph convolutional networks},'' \emph{The Semantic Web (ESWC), Lecture Notes in Computer Science}, vol.~10843, pp.~593--607, 2018.
}

\KBSreference{cho2014gru}{
K.~Cho, B.~van Merri{\"e}nboer, C.~Gulcehre, D.~Bahdanau, F.~Bougares,
  H.~Schwenk, and Y.~Bengio, ``\href{https://doi.org/10.3115/v1/D14-1179}{Learning phrase representations using RNN encoder-decoder for statistical machine translation},'' \emph{Proceedings of the 2014 Conference on Empirical Methods in Natural Language Processing (EMNLP)}, pp.~1724--1734, 2014.
}

\KBSreference{yang2015distmult}{
B.~Yang, W.-t. Yih, X.~He, J.~Gao, and L.~Deng, ``\href{https://scottyih.org/files/ICLR2015_updated.pdf}{Embedding entities and relations for learning and inference in knowledge bases},'' \emph{International Conference on Learning Representations}, 2015.
}

\KBSreference{cameo2012manual}{
{Event Data Project}, ``\href{https://github.com/openeventdata/Dictionaries/blob/master/CAMEO.Manual.1.1b3.tex}{CAMEO: Conflict and Mediation Event Observations, Event and Actor Codebook},'' \emph{Department of Political Science, Pennsylvania State University, version 1.1b3}, 2012.
}

\KBSreference{kunsch1989block}{
H.~R.~Künsch, ``\href{https://doi.org/10.1214/aos/1176347265}{The Jackknife and the Bootstrap for General Stationary Observations},'' \emph{The Annals of Statistics}, vol.~17, no.~3, pp.~1217--1241, 1989.
}

\KBSreference{loshchilov2019adamw}{
I.~Loshchilov and F.~Hutter, ``\href{https://arxiv.org/abs/1711.05101}{Decoupled weight decay regularization},'' \emph{International Conference on Learning Representations}, 2019.
}

\KBSreference{morris2019simulation}{
T.~P.~Morris, I.~R.~White, and M.~J.~Crowther, ``\href{https://doi.org/10.1002/sim.8086}{Using simulation studies to evaluate statistical methods},'' \emph{Statistics in Medicine}, vol.~38, no.~11, pp.~2074--2102, 2019.
}

\KBSreference{varma2006bias}{
S.~Varma and R.~Simon, ``\href{https://doi.org/10.1186/1471-2105-7-91}{Bias in error estimation when using cross-validation for model selection},'' \emph{BMC Bioinformatics}, vol.~7, no.~1, art.~91, 2006.
}

\KBSreference{cawley2010selection}{
G.~C.~Cawley and N.~L.~C.~Talbot, ``\href{https://www.jmlr.org/papers/v11/cawley10a.html}{On Over-fitting in Model Selection and Subsequent Selection Bias in Performance Evaluation},'' \emph{Journal of Machine Learning Research}, vol.~11, pp.~2079--2107, 2010.
}

\end{thebibliography}
\end{document}